\documentclass[aps,prd,reprint,superscriptaddress,longbibliography,floatfix,nofootinbib]{revtex4-2}

\newcommand{\ms}{\mathrm{M}_\odot}\providecommand{\msun}{\ms}
\newcommand{\chpm}{\mathcal{M}_\mathrm{chirp}}
\newcommand{\chipgen}{\chi_\mathrm{p}^\mathrm{gen}}
\newcommand{\chieff}{\chi_\mathrm{eff}}

\usepackage{bbm}
\usepackage{amsfonts}
\usepackage{amsmath}
\usepackage{amssymb}
\usepackage{graphicx}
\usepackage[dvipsnames]{xcolor}
\usepackage{booktabs}

\usepackage[hidelinks]{hyperref}

\begin{document}

\title{Identifying Subpopulations and Outliers in the GWTC-5.0 Binary Black Hole Merger Population With UMAP}
\author{Julius Gassert}\email{julius.gassert@campus.lmu.de}
\affiliation{McWilliams Center for Cosmology and Astrophysics, Department of Physics, Carnegie Mellon University, Pittsburgh, PA 15213, USA}
\affiliation{University Observatory, Faculty of Physics, Ludwig-Maximilians-Universität München, Scheinerstr. 1, 81679 Munich, Germany}

\author{A. J.~Amsellem}
\affiliation{McWilliams Center for Cosmology and Astrophysics, Department of Physics, Carnegie Mellon University, Pittsburgh, PA 15213, USA}

\author{I. Maga\~na~Hernandez}
\affiliation{McWilliams Center for Cosmology and Astrophysics, Department of Physics, Carnegie Mellon University, Pittsburgh, PA 15213, USA}

\author{A.~Palmese}
\affiliation{McWilliams Center for Cosmology and Astrophysics, Department of Physics, Carnegie Mellon University, Pittsburgh, PA 15213, USA}

\author{B.~Poczos}
\affiliation{Machine Learning Department, Carnegie Mellon University, Pittsburgh, PA 15213, USA}

\begin{abstract}

Population studies of LIGO/Virgo/KAGRA binary black hole (BBH) mergers often use strongly parametrized models that may obscure unexpected features, but the expanded gravitational wave transient catalog (GWTC) now enables flexible, agnostic approaches. Combining Uniform Manifold Approximation and Projection (UMAP) with a clustering algorithm and optimizing the hyperparameters, we find a stable low-dimensional representation of 259 BBH mergers in GWTC-5.0. Two major groups peak at chirp mass $\chpm \simeq 8\ \ms$ and $\simeq 30 \ \ms$. In addition, we find an intermediate-mass group at $\chpm \simeq 15 \ \ms$ with a broad mass ratio distribution (consistent with predictions from stable mass transfer and chemically homogeneous evolution) and a very low-mass group at $\chpm \simeq 6 \ \ms$ (compatible with partial-fallback isolated binaries). We identify three outliers, GW231123\_135430, GW241011\_233834 and GW241110\_124123, separated by their masses or effective inspiral spins. Posterior samples from the low-mass group show a stronger anti-correlation between mass ratio and effective spin $\chieff$ than higher-mass groups. Hierarchical Bayesian inference instead prefers a positive correlation at low masses and an anti-correlation at high masses, which largely cancel in a global fit. The change from the GWTC-3 anti-correlation reflects both the new data and the more flexible mass model. The $\chieff$ distribution broadens toward unequal masses at low and high chirp masses, but narrows at intermediate chirp masses. {The UMAP-groups may track a shift from isolated field binary evolution to dynamical formation channels.} We demonstrate that UMAP, combined with clustering and hyperparameter optimization, can robustly identify features in the BBH population. 

\end{abstract}

\maketitle

\section{Introduction} \label{sec:intro}

With the release of the Gravitational Wave Transient Catalog 5.0 (GWTC-5.0), the LIGO/Virgo/KAGRA (LVK) collaboration has significantly increased the number of known compact object mergers detected through gravitational waves (GWs) \cite{GWTC5ObsandUpdates, GWTC5Intro}. This catalog of confidently detected compact binary coalescences (CBCs) contains nearly twice as many events as the previous version, increasing the statistical power of population analyses. Characterizing and understanding the population of these GW events opens the possibility of studying the origin of compact objects and how they assemble into binaries.
 
Previous population studies have found structure and features in the population of compact objects (e.g., \cite{Abbott2019_GWTC12_Population,Safarzadeh2020_MChieff,Baxter2021,Rinaldi2021GMMPop,Ruhe2022NF4POP,Tiwari2023,Leyde2024_NPE_Pop,Callister_Chapter_Population,Callister2024ParameterFreeTour,GWTC4Population, GWTC5Population, GWTC6Population}). Often expressed in terms of the merger rate, two prominent features have been identified in the mass distributions of both primary and secondary objects: a peak at ${\sim} 10\ \ms$ and a second peak or knee at ${\sim} 35\ \ms$ \cite{GWTC2_Population, GWTC3Population, GWTC5Population, GWTC6Population}. The mass gap expected from (pulsational) pair-instability supernovae (PPISNe; e.g., \cite{Farmer2019MindTheGap}) appears to be populated in primary mass, although a gap may be present in the secondary masses
\cite{Tong2026MassGap,Antonini2026PISN, GWTC6Population}. Many features, such as a lower mass gap between neutron stars (NSs) and stellar-mass black holes (BHs), other gaps, or additional peaks are still under debate \cite{Tiwari2021,vanSon2022NoPeaksWOValleys,Farah2022BridgingTheGap,Farah2023,Ray2025NoGapButPeakLowEnd,70Mass_Bump_IMHAP,Tiwari2026,GWTC6Population}. Other active areas of research are investigations into correlations or an evolution of spin magnitudes and their alignments \cite{Callister2021qchieff,Adamcewicz2022UnequalMassLargerChieff,Vitale2022SpinAsYouLike,Amsellem2026UMAP,GWTC5Population,Flanagan2026TransitionsInQandChieff,GWTC6Population}. Together with theoretical predictions and simulations of BH formation channels, the observations and trends outlined above are not only used to explain and characterize the evolution of the global population of BH mergers, but also of potential subpopulations originating from separate formation channels (see, e.g., \cite{Zevin2021_Pop,Chen2026SMTqRelation,Guttman2026Subpops,Sridhar2026Peak}).

Given the prospect of separating different black hole subpopulations due to different evolutionary origins, significant efforts have been made to interpret the compact object population astrophysically. Traditionally, hierarchical Bayesian inference methods are used to constrain a population model. The choice of population model can strongly influence the downstream analysis. Commonly, one differentiates between strongly and weakly modeled approaches. The strongly modeled approaches describe the merger rate as a combination of a few simple distributions, such as a (broken) power law and Gaussian peaks. Weakly modeled methods include spline models, Gaussian processes, and machine-learning (ML) techniques \cite{Rinaldi2021GMMPop,Edelman2022,Ruhe2022NF4POP,Farah2023,Ray2023,Ray2024,Leyde2024_NPE_Pop,MaganaHernandez:2025fkm,MaganaHernandez:2025cnu,Sridhar2026Peak}. The model-dependent methods can directly constrain an interpretable set of astrophysically meaningful model parameters. In contrast, weakly modeled approaches employ more flexible, often higher-dimensional parameterizations that impose fewer assumptions on the functional form of the underlying population, at the cost of a less direct astrophysical interpretation. 

Using a weakly modeled approach, we identify clusters or overdensities in the population of binary black hole (BBH) mergers. A suitable algorithm to identify structure and overdensities from a dataset is Uniform Manifold Approximation and Projection (UMAP) \cite{2018arXivUMAP, mcinnes2018umap}. UMAP embeds high-dimensional data in a low-dimensional space, revealing apparent cluster structure without assigning cluster labels itself. UMAP has been shown to offer a weakly modeled data-driven approach to characterizing the current population of BBH mergers in \cite{Amsellem2026UMAP}. There, we identify multiple subpopulations and interpret these as potentially originating from different formation channels based on GWTC-3 data, and identify the Low Mass group as the main driver of the observed mass ratio--effective inspiral spin anti-correlation \cite{Callister2021qchieff, Adamcewicz2023qchieff, GWTC3Population}. Building upon the work of \cite{Amsellem2026UMAP}, we improve the way we account for the stochasticity in the data sampling, UMAP, and the freedom of hyperparameter choice. Furthermore, we use an updated BBH catalog and apply this framework to GWTC-5.0, with 259 confidently detected BBH mergers. Together with a hierarchical Bayesian population inference of the individual UMAP-motivated groups, we astrophysically interpret our findings in light of formation channel predictions.

We first present the GWTC data in Section \ref{sec:data}. In Section \ref{sec:methods} we outline the algorithms used and explain the hyperparameter optimization to choose the fiducial low-dimensional representation of the GWTC BBH mergers. We present our results in Section \ref{sec:results}. This includes a characterization of the identified subpopulations in the embedding space and an outlier ranking of events that separate from the overall population. We then perform a two-stage hierarchical Bayesian inference in chirp-mass regions motivated by the UMAP groups. We discuss our findings in Section \ref{sec:discussion} and conclude in Section \ref{sec:conclusion}.

\section{Data} \label{sec:data}

\subsection{Gravitational Wave Transient Catalog \& Additional Events} \label{subsec:GWTC}

To perform population analysis with UMAP, we use data from GWTC-5.0 \cite{GWTC5ObsandUpdates, GWTC5Intro}. We use the publicly available parameter estimation (PE) samples from
\cite{GWTC5PosteriorsZenodoP1}. We adopt the usual false-alarm rate (FAR) threshold of 1 per year to select confident detections only and require a probability of astrophysical origin $p_\mathrm{astro} > 0.5$ \cite{GWTC5Population}. We also focus on the BBH population alone. After these cuts, our catalog contains 259 BBHs, identical to the BBH dataset in \cite{GWTC5Population}. {GWTC-6.0 was released during the finalization of this work \cite{GWTC6Overview}. We retain GWTC-5.0 for our analysis and compare our findings against the GWTC-6.0 population results \cite{GWTC6Population} where relevant.}

Individual event samples in the releases were obtained using different waveform models \cite{GWTC5MethodsforPE}. For GWTC-3 and earlier we use \texttt{Mixed} samples. \texttt{NRSur7dq4} is the preferred option for GWTC-4.1 and GWTC-5.0, following \cite{GWTC5Population}. If \texttt{NRSur7dq4} is not available, we choose \texttt{Mixed} samples in GWTC-4.1 and \texttt{IMRPhenomXPHM\_SpinTaylor} in GWTC-5.0. \texttt{Mixed} samples are equally weighted from \texttt{IMRPhenomXPHM\_SpinTaylor} and \texttt{SEOBNRv5PHM}. See Sec.~2 of \cite{GWTC5MethodsforPE} for an overview of the different waveform models. Processing time and execution speed are highly variable in the PE process per event and waveform model, yielding varying numbers of samples per waveform model and across events. This gives anywhere between $\mathcal{O}(10^3)$ and $\mathcal{O}(10^6)$ samples per event.

The event samples include parameters such as the primary and secondary masses ($m_1$, $m_2$), luminosity distance ($d_\mathrm{L}$), dimensionless spin magnitudes ($a_1$, $a_2$), tilt angles that quantify the misalignment between the orbital angular momentum of the combined system and the individual black hole spins ($\tau_1$, $\tau_2$), azimuthal angles ($\phi_1$, $\phi_2$), and the effective inspiral spin parameter ($\chi_\mathrm{eff}$). The effective inspiral spin parameter $\chi_\mathrm{eff}$ is the spin parameter best constrained by GW measurements and, therefore, is of particular interest. It is a mass-weighted projection of the individual spin vectors onto the orbital angular momentum axis, defined in the range $[-1,1]$:

\begin{equation}
    \chi_\mathrm{eff} = \frac{m_1a_1\cos\tau_1 + m_2a_2\cos\tau_2}{m_1+m_2}.
\end{equation}

As is typically done in population studies, we choose to work in the source-frame. For the conversion between source- and observer-frame, we assume a standard flat-$\Lambda$CDM cosmological model throughout this work, with parameters $H_0 = 67.9 \ \mathrm{km}\ \mathrm{s}^{-1}\ \mathrm{Mpc}^{-1}$ and $\Omega_\mathrm{m} = 0.3065$ as measured in \cite{Planck2016}.

The GWTCs provide a range of binary merger parameters. However, some of these parameters are not of interest and/or not well constrained by the GW measurement. This motivates the choice of a fiducial input parameter space for UMAP, including the primary and secondary source-frame masses, $m_1$ and $m_2$, the redshift $z$, and the spin parameter $\chi_\mathrm{eff}$. {While we follow the choices laid out} in \cite{Amsellem2026UMAP}, {we also examine alternative configurations in which} the precessing spin parameter ($\chi_\mathrm{p}$) and generalized precessing spin parameter ($\chipgen$) are added as UMAP inputs or selected parameters are omitted \cite{Gerosa2021chipgen}. These configurations are discussed in Appendices \ref{sec:appendix_verification} and \ref{appendix:3DEmbeddings}.

\subsection{Data Preprocessing} \label{subsec:preprocessing}
From the original per-event data, we randomly select 400 individual samples per event, to equalize the individual-event contribution to the overall UMAP input and reduce computational cost. This leaves us with 103,600 samples across all GW BBH merger events in GWTC-5.0.

We replace the PE priors with a common reference prior, for two reasons. For poorly measured parameters the stacked posteriors largely trace the PE prior, which UMAP would otherwise pick up as structure. In addition, the PE priors differ across catalog releases (see below). We choose the simplest reference prior: dividing by the PE prior corresponds to a flat density in $(m_{1,\mathrm{src}},m_{2,\mathrm{src}},z,\chi_\mathrm{eff})$ over the sampled support. In the hierarchical inference (Section \ref{subsec:bayesian_popinf}), the population model takes the place of this flat reference prior. The priors used for GWTC-4.1/5.0 PE are described in \cite{GWTC5MethodsforPE}: uniform in detector-frame component masses, uniform in comoving volume and source-frame time, and uniform in spin magnitude with isotropic spin orientations. The \texttt{nocosmo} PE samples of GWTC-3 instead use a luminosity-distance prior $\pi(d_L)\propto d_L^2$, which we remove as well. We also convert from detector-frame to source-frame quantities using Planck cosmological parameters \cite{Planck2016}, which then induces a prior $\pi(z)$ given below. Thus, following \cite{Callister2021Priors}, we express the PE prior (denoted by $\pi$) to be undone in source-frame variables as
\begin{align}
    \pi(m_{1,\mathrm{src}},m_{2,\mathrm{src}},z,\chi_\mathrm{eff})
    &\propto \pi(m_{1,\mathrm{det}},m_{2,\mathrm{det}},\chi_\mathrm{eff})
    \\&\times(1+z)^2 \pi(z).
\end{align}
Here, $\pi(z)$ is the effective redshift prior of the samples: $\pi(z) \propto d_\mathrm{L}^2(z)\,\mathrm{d}d_\mathrm{L}/\mathrm{d}z$ for the \texttt{nocosmo} samples of GWTC-3, whereas $\pi(z) \propto (1+z)^{-1}\,\mathrm{d}V_\mathrm{c}/\mathrm{d}z$ for GWTC-4.1 and GWTC-5.0. Only this distance/redshift prior changes between the two cases, while the detector-to-source-frame change is common to both.

Following these conversions, the resulting BBH data does not represent the source population, however, because of selection effects of the detectors. Note that there are two aspects of selection effects at play here, which can be understood in the following way:
\begin{enumerate}
    \item Real GW events that occurred during the observation runs were missed and thus no samples of these events are available at all.
    \item A more subtle selection effect arises from PE: some samples may have parameter combinations describing a GW event that would be unlikely to be detected by the LVK detectors in the first place. In other words, the PE process may ascribe parameters to a detected signal, which -- if that sample truly described the GW event -- would be unlikely to be detected at all.
\end{enumerate}

In our framework, we can only provide a meaningful correction to the second effect, which requires the detection probability $P(\mathbb{D}|\theta)$ for every sample of every event. For the GWTC-3 events, we use the emulator of \cite{Callister2024NNEmulator} to estimate $P(\mathbb{D}|\theta)$, while the newer GWTC-4.1 and GWTC-5.0 events' detection probabilities are estimated using \cite{Gassert2026PDet}. Combining the two modifications to the PE samples, joint weights per event sample $j$ may be constructed to account for both the PE priors and the detection probability:

\begin{align}
    w_j(\theta) = \frac{P(\mathbb{D} | m_{1,\mathrm{src}}^j, m_{2,\mathrm{src}}^j, z^j, \chi_\mathrm{eff}^j)}{\pi(m_{1,\mathrm{src}}^j, m_{2,\mathrm{src}}^j, z^j, \chi_\mathrm{eff}^j)}.
\end{align}
Using these weights, we perform a Kernel Density Estimate (KDE) of the samples per event. Subsequently, a new set of samples without the PE priors and with the partial correction of selection effects may be obtained through rejection sampling from the KDE. We use these reweighted samples for UMAP and the pooled-sample distributions. Before applying UMAP, we standardize each parameter to zero mean and unit variance.

We have outlined that we transform the raw PE samples into the source-frame, undo the priors and partially remove selection effects. However, unlike traditional hierarchical Bayesian inference, we cannot fully account for the selection function of the GW detectors. Thus, the results obtained with UMAP should be interpreted as a characterization of the detected population in the source-frame rather than the full source population. We show in Appendix \ref{subsec:Reweighting} that omitting the selection function weights does not significantly alter the results.

\section{Methods} \label{sec:methods}

We use UMAP \cite{mcinnes2018umap,2018arXivUMAP} and Hierarchical Density-Based Spatial Clustering of Applications with Noise (HDBSCAN) \cite{Campello2013,McInnes2017HDBSCAN} to search for {clusters} in the detected BBH sample{, which may be linked to different formation channels}. We optimize the algorithm hyperparameters across different data-sampling and UMAP seeds, and select a representative embedding for the subsequent analysis in a data-driven way. We then examine group membership {of individual BBH merger events}, rank event outliers, and use hierarchical Bayesian inference to study the population properties of chirp-mass regions motivated by the UMAP/HDBSCAN groups. We outline these steps below, with the algorithmic details and population-model definitions given largely in the appendices.

\subsection{Embedding and Group Identification} \label{subsec:how_umap_HDBSCAN_work}

Following \cite{Amsellem2026UMAP}, we use UMAP to obtain a two-dimensional embedding of the standardized, reweighted event posterior samples described in Section \ref{subsec:preprocessing}. We choose our fiducial input parameters to be $(m_1,m_2,z,\chi_\mathrm{eff})$, motivated by their astrophysical relevance and relatively high measurement precision. We vary the input parameters in Appendix \ref{subsec:inputs_consistent} and find little sensitivity of the embeddings with respect to different input spaces. 

UMAP constructs a local manifold approximation of the data's neighborhood structure around each sample. These local representations are then fused together into a global representation. UMAP subsequently finds a lower-dimensional embedding of the data, which results in a low-dimensional metric that is inhomogeneous, so distances between samples are not uniform over the embedding space. We keep 400 samples per event, giving each event an equal contribution while retaining information about the uncertainty and overlap of the single-event posterior distribution. Each event can therefore extend across the embedding, with samples potentially dispersing across different clusters. 

UMAP only produces the low-dimensional embedding. Cluster identification and group assignment is subsequently performed by HDBSCAN \cite{Campello2013,McInnes2017HDBSCAN}. This ensures consistency between different embeddings and accelerates the process compared to a visual, manual framework. HDBSCAN is a density-based clustering algorithm suited to be used with UMAP and it assigns a group or noise label to each sample in the embedding space.

Because UMAP and HDBSCAN rely on many hyperparameters, we vary a subset of these found to be most influential to the embedding outputs during the optimization process. We summarize the varied hyperparameters and their ranges during the optimization in Appendix \ref{app:search_implementation} (Table  \ref{tab:fiducial_hyperparameters}). Note that UMAP uses stochastic gradient descent while optimizing the low-dimensional representation, so reproducibility is only guaranteed when setting a random seed.

\subsection{Hyperparameter Optimization and Fiducial Embedding Selection}
\label{sec:HypOpt_method}

The UMAP and HDBSCAN hyperparameters control the scales at which clusters are resolved{, how easily samples are assigned to separate groups, and how densely packed clusters appear}. The resulting embedding depends on both the samples drawn for each event and the stochastic steps within UMAP. We extend the analysis of Ref.~\cite{Amsellem2026UMAP} by jointly optimizing the UMAP and HDBSCAN hyperparameters over multiple data-sampling and UMAP seeds. For each hyperparameter configuration, we run 48 realizations using six data-sampling seeds and eight UMAP seeds. We compare the resulting {embeddings to determine how consistently samples fall in the same group.}

The hyperparameter optimization must account for both uncovering a meaningful amount of structure, i.e., finding a reasonable number of clusters in each embedding, and the consistency of sample clusters across realizations, i.e., stability. Stability alone {(subsequently also referred to as finding stable group labels for each BBH sample)} favors a coarse partition that misses smaller features. Maximizing the number of clusters, on the other hand, favors fragmentation {that may not reflect astrophysical structure.} {We thus define an objective function that is dependent upon the number of clusters and the consistency of the samples falling in those clusters}. Cluster compactness and separation enter with smaller weights. We maximize the objective using \textsc{Optuna} \cite{optuna_2019}. It performs sequential trials in which a configuration of hyperparameters is tested. Subsequent trials in the hyperparameter search are then guided by the previous trials.

We proceed with the hyperparameter optimization in two stages. In an exploratory stage, we examine the tradeoff between resolving more clusters and obtaining stable group labels. We then use these results to refine the optimization, favoring a narrower range of cluster counts. The final adopted objective includes a Gaussian cluster-count regularizer centered on eight clusters. This favors an average of eight clusters across the embeddings but does not require it.

The hyperparameter optimization only provides the hyperparameters, leaving the choice of embedding across the 48 seed-dependent realizations. For the adopted hyperparameters, we choose as the fiducial embedding the realization with the greatest average agreement in sample co-membership with the other 47 realizations. Co-membership describes the association between samples based on whether they are assigned to the same cluster across different embeddings (see Appendix \ref{subsec:objective_score} for more details). The fiducial embedding is then used to describe the groups, rank outliers, perform the hierarchical Bayesian group-based inference, and relate groups to astrophysical formation channels. However, we compare all 48 realizations to assess which features are consistently recovered and which depend on the choice of realization. The objective function, search ranges, adopted settings, and fiducial-selection criterion are given in Appendix \ref{sec:HypOpt}. To further test dependencies of the interpretations, we examine the choice of embedding and the sensitivity to reweighting, input parameters, event summaries, and output dimensionality in Appendices \ref{sec:appendix_verification} - \ref{subsec:embedding_comparison}.
\begin{figure*}[!htpb]
    \centering
    \includegraphics[width=1\textwidth]{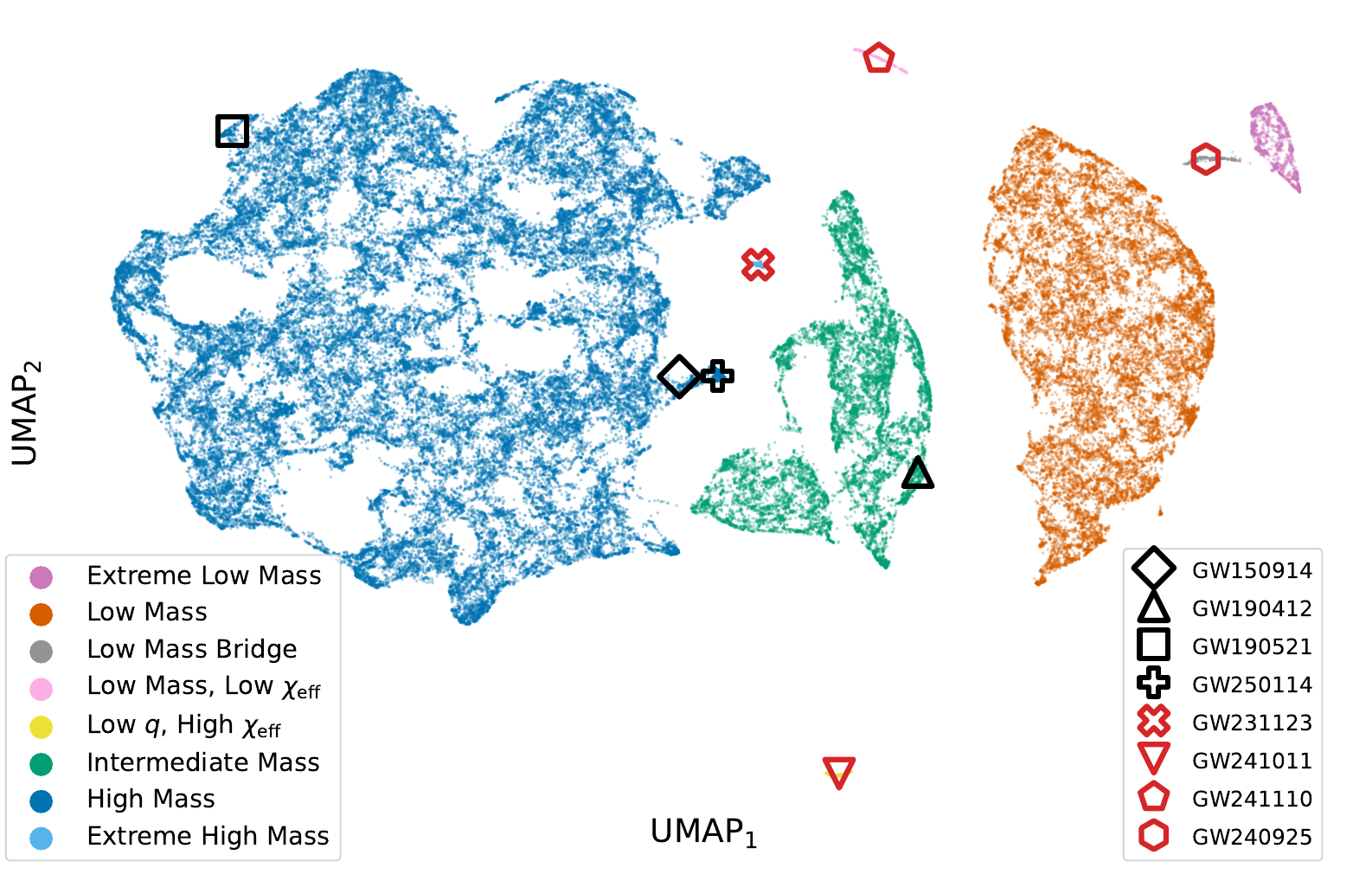}
    \caption{Low-dimensional fiducial representation of the GWTC-5.0 data using UMAP and HDBSCAN with the best hyperparameters after the \textsc{optuna} optimization run. A total of 8 groups are identified, of which three are ``major'' in the sense that they contain the majority of samples from a significant number of events. Four groups contain mostly samples from just one event, while the Extreme Low Mass group contains nearly all of four events' samples. We mark the main contributing event to each single-event group in red, among some other notable events in black.}
    \label{fig:embedding_fiducial}
\end{figure*}
\section{Results} \label{sec:results}

\subsection{UMAP Results} \label{subsec:UmapResults}

We present the fiducial embedding, describe the physical parameter distributions of the groups, assess their stability and rank outliers. We note that the UMAP coordinates themselves have no direct physical interpretation. We report all results with 90\% credible intervals (CIs), unless otherwise stated. We also shorten GW designations to their date only, e.g., GW240925\_005809 becomes GW240925, wherever applicable.

\subsubsection{Fiducial Embedding: Characterization of Groups} \label{subsubec:res_fiducial}

We show the fiducial embedding with group labels in Figure \ref{fig:embedding_fiducial}. For comparison, Appendix \ref{subsec:baseline} shows the embeddings for the default UMAP hyperparameters and for those of the GWTC-3 analysis \cite{Amsellem2026UMAP}. We demarcate the locations of some special GW events in the embedding space. For this representative embedding, we find three large groups: the Low Mass group (48 events), the Intermediate Mass group (32 events), and the High Mass group (171 events). In addition, four single-event groups (Extreme High Mass/GW231123; Low $q$, High $\chi_\mathrm{eff}$/GW241011; Low Mass, Low $\chi_\mathrm{eff}$/GW241110; Low Mass Bridge/GW240925) and a small but consistent Extreme Low Mass group (GW190924, GW230627, GW240413 and GW241109) are identified. Although samples from one event can spread across different groups, we find that they generally stay within a single group. In total, only 13 BBH mergers have more than 5\% of their samples spread across different groups. Nine of these spread between the High Mass and Intermediate Mass groups.

To motivate our naming based primarily on the masses and spins, we summarize the medians and 5th--95th percentile ranges of multiple BBH parameters within each group in Table \ref{tab:GroupIntervals}.
\begin{table*}[!t]\centering

\caption{Median and 5th--95th percentile range of the pooled posterior samples in each group for the GW parameters considered in the fiducial analysis.\label{tab:GroupIntervals}}
\begin{ruledtabular}\begin{tabular}{lccccccc}
  \multicolumn{1}{c}{Group Name} & \multicolumn{1}{c}{$N_\mathrm{events}$}& \multicolumn{1}{c}{$\chpm \ [\ms]$} & \multicolumn{1}{c}{$m_1 \ [\ms]$} &
  \multicolumn{1}{c}{$m_2 \ [\ms]$} & \multicolumn{1}{c}{$q$} & \multicolumn{1}{c}{$\chieff$} & \multicolumn{1}{c}{$z$}
\\
Extreme Low Mass & 4 & $5.84^{+0.45}_{-0.63}$ & $8.7^{+3.0}_{-2.0}$ & $5.3^{+1.2}_{-1.4}$ & $0.60^{+0.32}_{-0.26}$ & $0.06^{+0.13}_{-0.10}$ & $0.09^{+0.06}_{-0.05}$ \\
Low Mass Bridge & 1 & $6.94^{+0.26}_{-0.21}$ & $9.2^{+1.3}_{-1.1}$ & $6.99^{+0.92}_{-0.94}$ & $0.76^{+0.21}_{-0.17}$ & $0.03^{+0.05}_{-0.04}$ & $0.06^{+0.03}_{-0.04}$ \\
Low Mass & 48 & $8.4^{+1.4}_{-1.2}$ & $12.9^{+7.8}_{-3.5}$ & $7.4^{+2.3}_{-2.7}$ & $0.58^{+0.35}_{-0.34}$ & $0.11^{+0.23}_{-0.19}$ & $0.15^{+0.14}_{-0.10}$ \\
Low $q$, High $\chieff$ & 1 & $9.09^{+0.11}_{-0.13}$ & $19.5^{+3.0}_{-2.5}$ & $6.04^{+0.66}_{-0.78}$ & $0.31^{+0.08}_{-0.07}$ & $0.51^{+0.06}_{-0.05}$ & $0.04^{+0.01}_{-0.01}$ \\
Low Mass, Low $\chieff$ & 1 & $9.86^{+1.08}_{-0.98}$ & $14.7^{+5.4}_{-3.5}$ & $8.9^{+2.1}_{-2.3}$ & $0.61^{+0.30}_{-0.25}$ & $-0.41^{+0.20}_{-0.23}$ & $0.14^{+0.07}_{-0.06}$ \\
Intermediate Mass & 32 & $15.2^{+7.4}_{-3.3}$ & $24.4^{+12.7}_{-7.7}$ & $13.6^{+9.5}_{-5.8}$ & $0.61^{+0.33}_{-0.37}$ & $0.09^{+0.35}_{-0.32}$ & $0.21^{+0.22}_{-0.12}$ \\
High Mass & 171 & $31^{+23}_{-11}$ & $45^{+39}_{-16}$ & $30^{+23}_{-13}$ & $0.68^{+0.27}_{-0.36}$ & $0.01^{+0.53}_{-0.52}$ & $0.39^{+0.55}_{-0.27}$ \\
Extreme High Mass & 1 & $106^{+13}_{-14}$ & $132^{+18}_{-19}$ & $112^{+18}_{-18}$ & $0.86^{+0.12}_{-0.14}$ & $0.31^{+0.32}_{-0.49}$ & $0.27^{+0.25}_{-0.19}$ \\
\end{tabular}\end{ruledtabular}
\end{table*}
From the ranges of the intra-group parameters, their separation is mostly based on chirp mass and $\chi_\mathrm{eff}$. Compared to our previous analysis \cite{Amsellem2026UMAP}, we do not find the same ``Bridge'' group in this fiducial embedding. Although hints of it appeared in the baseline and GWTC-3-like embeddings displayed in Figure \ref{fig:embeddings_baseline}, the Intermediate Mass group and High Mass group in our fiducial GWTC-5.0 embedding appear more disjoint. Few samples connect one of the Intermediate Mass group's blobs to the High Mass group. This bridge-like feature in the fiducial embedding is less populated and in a different parameter-space region compared to the Bridge-like feature in either of the baseline results. Moreover, the GWTC-3 Bridge group primarily contained samples of event GW200225. In the fiducial embedding, these samples all lie at the top of the Intermediate Mass group. Across all events that populated the Bridge group in GWTC-3, only three samples (all from event GW170104) appear in the bottom-left bridge-like feature of the fiducial embedding seen in Figure \ref{fig:embedding_fiducial}. Taken together, this indicates that the GWTC-3 Bridge group is no longer recovered as a coherent structure in the fiducial GWTC-5.0 embedding. Its events have largely been absorbed into the Intermediate Mass group, and the very sparse bridge-like connection at the bottom left is made up of a distinct mix of events.

Although this fiducial GWTC-5.0 embedding was quantitatively selected as the most representative, there are a significant number of embeddings with the same hyperparameters but different seeds where HDBSCAN does not identify an Intermediate Mass group. While all embeddings contain a significant over-density next to the High Mass group that may be interpreted as the Intermediate Mass group, this over-density is labeled by HDBSCAN as a separate cluster in ${\sim} 40\%$ of embeddings. In most of the remaining embeddings, the lack of separation is due to a clear and substantive (in terms of samples) bridge-like connection to the High Mass group. We note also that there exist several cases where visual inspection would likely identify a clearly separated additional structure as the Intermediate Mass group, while HDBSCAN does not. Thus, a fully separate Intermediate Mass group is a less stable structure compared to the other groups. The Intermediate Mass group could also reflect an ``evolution'' of the previously identified Bridge group in GWTC-3 \cite{Amsellem2026UMAP} when moving on to GWTC-5.0: given the new data and hyperparameter optimization, the bridge feature is now either divided up (as in the fiducial result) or truly connects the upper parts of the Intermediate Mass and High Mass groups (morphologically similar to the GWTC-3 result). Some examples of the latter case are presented in Appendix \ref{subsec:embedding_comparison}.

The fiducial embedding is quite similar to our baseline results (i.e. those with the default UMAP hyperparameters and the GWTC-3 analysis): special events, like GW241011 or GW231123, separate from the main clusters, and the main clusters themselves are reproduced as well. {The Intermediate Mass group now separates more clearly than in the baseline results, while still indicating some bridge-like features}. We can also see that some of the small satellite groups  from the baseline embeddings, similarly to the Intermediate Mass group, separate more prominently in the fiducial embedding as the Extreme Low Mass and Low Mass Bridge groups. Furthermore, GW250114, the event with the highest signal-to-noise ratio (SNR) to date, occupies an edge of the largest cluster in the fiducial embedding. GW190521, previously debated as a population outlier \cite{GWTC2_Population,Amsellem2026UMAP}, is located at an edge of the High Mass group but is not identified as a disjoint group. Nonetheless, we sometimes observed this event to separate for other seeds and/or UMAP hyperparameters and further investigate its group membership in Sections \ref{subsubsec:softmembership} and \ref{subsubsec:outlierranking}.

\begin{figure*}[!t]
    \centering
    \includegraphics[width=\textwidth]{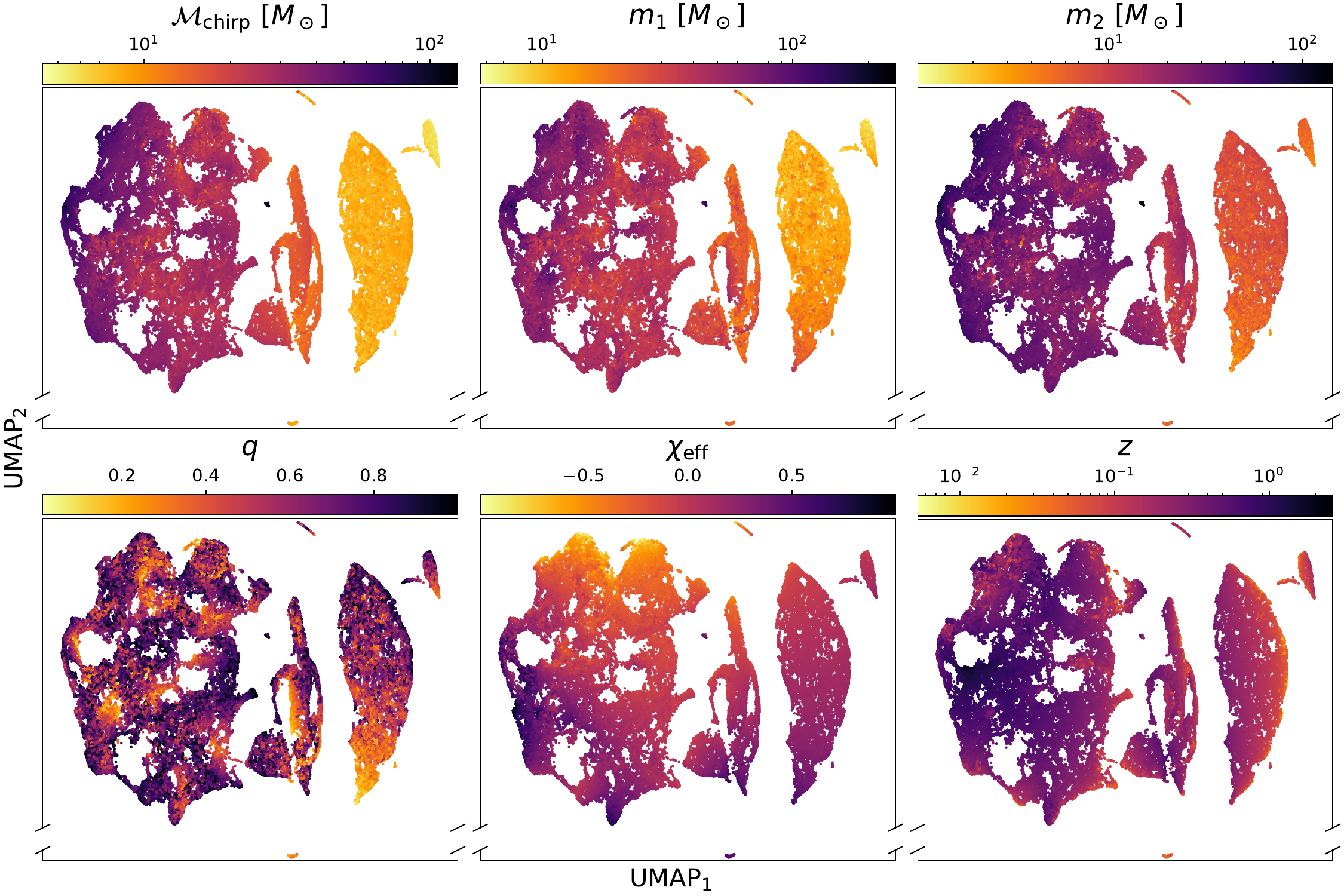}
    \caption{Two-dimensional embedding space of the fiducial UMAP embedding with color-coded parameter values for each BBH sample. From top left to bottom right, we show the chirp mass $\chpm$, primary mass $m_1$, secondary mass $m_2$, mass ratio $q$, effective inspiral spin $\chi_\mathrm{eff}$ and redshift $z$. Notice that the color values are on a log scale for $\chpm$, $m_1$, $m_2$, and $z$.}
    \label{fig:embedding_fiducial_parameter_evolution}
\end{figure*}

We show the color-coded GW parameters of each sample in the fiducial embedding in Figure \ref{fig:embedding_fiducial_parameter_evolution}. As in GWTC-3, the masses show the clearest separation between the groups and are mostly smoothly evolving within groups. From right to left (decreasing values along UMAP$_1$), masses generally increase. The Extreme High Mass group, consisting of GW231123, forms an island between the Intermediate Mass and High Mass groups and breaks this otherwise consistent trend. The mass ratio $q$ evolves somewhat smoothly only within the lower mass groups, increasing along UMAP$_2$. The Intermediate and High Mass groups show no clear $q$-evolution but exhibit finer substructure and sub-clusters in $q$ along varying directions. $\chi_\mathrm{eff}$ changes smoothly, mostly along UMAP$_2$, decreasing from bottom to top in most groups. Only within the High Mass group is the axis slightly rotated. Lastly, the redshift mostly follows the mass evolution, albeit with the largest values concentrated in a middle part of the High Mass group rather than directly at the edges. Also, some of the edges of the High Mass and Intermediate Mass groups do not follow the overall evolution across the embedding space but dip to lower redshift values.

Overall, we find clear structure in the GWTC-5.0 BBH population that is largely consistent with previous results and driven primarily by black hole masses. Compared to the baseline runs with non-optimized hyperparameters, we find variations in group stability and finer structure that warrant further investigation below.

\subsubsection{Soft Membership and Sample Spread} \label{subsubsec:softmembership}

\begin{figure}[!htbp]
    \centering
    \includegraphics[width=0.48\textwidth]{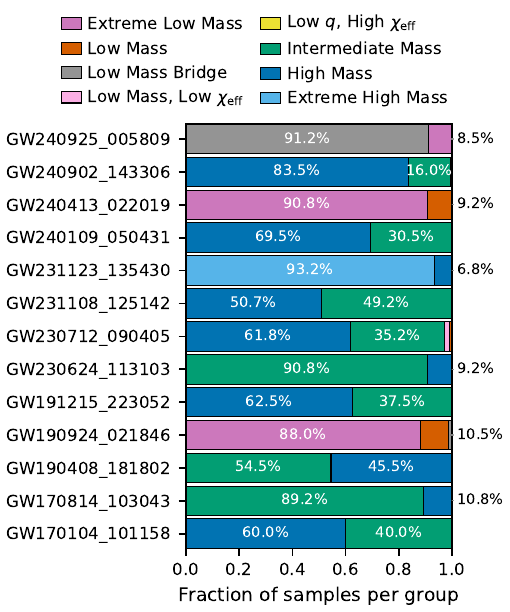}
    \caption{Sample spread across different groups. We only display events if more than 5\% of their samples are found in more than a single group. Most events with a significant spread have samples in the Intermediate Mass and High Mass groups.}
    \label{fig:group_fractions}
\end{figure}

Group membership for individual samples in the fiducial embedding is assigned using HDBSCAN with a ``hard'' label. This means a sample can belong to only one group. Alternatively, we can assign ``soft'' membership labels, based on the co-association matrix $M_{ij}$ (see Appendix \ref{subsec:choosingfiducial}). Essentially, over the 48 embeddings for the fiducial UMAP hyperparameters, the co-association matrix gives a fractional value of identical group assignments per sample. We can average over each event's samples to determine its mean group membership. This allows us to compare the soft average membership over all 48 embeddings against the fiducial hard label. Among all 103,600 samples, we only find 1,468 samples (i.e., $<1.5\%$) from 50 distinct events for which the soft membership differs from the hard label (disagreement). Even within these 50 events, the disagreement is typically confined to a handful of samples: the median number of disagreeing samples per event is only 1.6\%. We only find 13 events (5\% of all events) for which more than 5\% of their samples have a differing soft average membership versus the hard label in the fiducial embedding. These events coincide exactly with the events that have more than 5\% of their samples spread across different groups in our fiducial embedding. We show this sample spread in Figure \ref{fig:group_fractions}.

In Figure \ref{fig:group_fractions}, we find three events that were spread across different groups in the previous analysis of GWTC-3 \cite{Amsellem2026UMAP}. GW170104, GW190408, and GW191215 had samples spread across the Bridge and High Mass groups. Here, we find that samples from the same events spread between the Intermediate Mass and High Mass groups. This further suggests that the previously tentatively identified Bridge group may have been incorporated into the Intermediate Mass and High Mass groups given the additional data and hyperparameter optimization.

We also note again that the Intermediate Mass group appears often but not always. This is also a result of the partially fragile label assignments by HDBSCAN, which results in the soft group membership disagreement rate being highest for samples in the Intermediate Mass group as discussed. It also results in a few events having samples spread relatively evenly between the High Mass and Intermediate Mass groups, as displayed in Figure \ref{fig:group_fractions}. Therefore, it is unclear whether the Intermediate Mass group is induced only by our clustering and group-finding strategy or is a real feature of the data. We discuss this group in more detail and compare with population analyses in Section \ref{sec:discussion}.

Additional events with a large sample spread between groups are mainly found in the very low-mass regime. The Low Mass Bridge is primarily populated by samples from GW240925, but its samples extend into the Extreme Low Mass group too. The Extreme Low Mass group consists of the majority of samples from four distinct events. However, two events in that group, GW240413 and GW190924, have a significant number of samples located in the Low Mass group as well. Although this suggests some fragility of this group, we find it in the large majority of embeddings, irrespective of UMAP hyperparameters and seeds, as well as in both baseline embeddings (at the rightmost edge of the embedding space in Figure \ref{fig:embeddings_baseline}). The consistency of this feature would suggest evidence for a real group.

On the high-mass end, samples from GW231123 are mostly confined to its corresponding Extreme High Mass group, with a few samples in the High Mass group. The remaining two single-event groups do not contain a significant number of samples that fall into a different group. This is also reflected in the small disagreement between soft membership and hard labels, where only GW241110 has any sample disagreement at all. Furthermore, we consistently observe these two groups across seeds and hyperparameters and in the baseline results (see Appendix \ref{subsec:baseline}). We quantify their deviation from the general population in the following Section \ref{subsubsec:outlierranking}.

Given the soft membership, fractional sample group membership and embedding consistency, we can surmise that the groups are stable overall. The Low Mass and High Mass groups are the most consistent features identified across UMAP and HDBSCAN hyperparameters and UMAP and data-sampling seeds. This assessment is based on all the embeddings that we have examined throughout our analysis, as well as the fact that few samples spread across different groups (particularly compared to the group sizes). Additionally, there is little disagreement in group membership of individual samples. Similarly, we almost always find the two special spin events, GW241011 and GW241110, and GW231123 as separate groups, with unambiguous group memberships. We recover the Extreme Low Mass group, a satellite of the Low Mass group, almost as often. Among the generally stable results, the Intermediate Mass group remains the most tentative feature in this fiducial result.

\subsubsection{Outlier Ranking} \label{subsubsec:outlierranking}

Some of the groups we identify are made up mainly of samples from a single event. In addition, some events lie at group edges or other particular regions of the embedding space. It is natural to question how different these events are compared to the overall population, motivating a UMAP-independent quantification of outlier status for both single-event groups and events within a group. HDBSCAN internally computes the Global-Local Outlier Scores from Hierarchies (GLOSH) by measuring how dense the local neighborhood of a sample is in the low-dimensional representation compared to the expected density of the cluster in which the sample resides \cite{GLOSH}. However, GLOSH only provides outlier scores for within-cluster samples, and may depend on the HDBSCAN hyperparameters \cite{GLOSH}. For these reasons, we use the energy distance to compute an outlier score in the high-dimensional space and compare it to the results from the fiducial embedding.

The energy distance defines a metric between two probability distributions \cite{SZEKELY20131249}. Let $X$ and $Y$ denote independent random vectors drawn from the posterior distributions of two GW events, with cumulative distribution functions $F_X$ and $F_Y$, respectively. Defining
\begin{align}
    d_{XY} \equiv \mathbb{E}\!\left[\lVert X-Y\rVert\right],
\end{align}
where $\mathbb{E}$ denotes the expected value, the squared energy distance is
\begin{align}
    D(F_X,F_Y) = 2d_{XY}-d_{XX'}-d_{YY'},
\end{align}
where $X'$ and $Y'$ are independent copies of $X$ and $Y$.

We compute $D_{ij} \equiv D(F_i,F_j)$ between all pairs of the 259 BBH events in the standardized high-dimensional input space of UMAP ($m_1$, $m_2$, $z$, $\chi_\mathrm{eff}$). Although $D_{ii} = 0$ for exact distributions, estimating it from a finite number of posterior samples introduces a sampling noise floor $> 0$ even between two independent draws from the same GW event. Additionally, this noise floor scales with the width of each event's posterior distribution; poorly constrained events have a significantly larger self-distance floor than events with a tight posterior. This can bias raw pairwise comparisons. We therefore divide $D_{ij}$ by the noise floors of $i$ and $j$ added in quadrature, $R_{ij} = D_{ij}({\sigma_i^2+\sigma_j^2})^{-1/2}$, where $\sigma_i$ is the mean energy distance between 100 bootstrap resamples of event $i$ with itself.

This energy-distance compares only two distributions, and thereby two GW events, at once. For a more global perspective, it is possible to evaluate the energy-based distance of one event to multiple others in its vicinity. Therefore, for each event, we compute the $k$-nearest-neighbor ($k$-NN) average for $k = 1$, $k = 5$, $k=10$ and $k=25$ of the energy-based distances. We find no significant changes for different {$k \geq 5$}, suggesting that these results above this threshold are stable. The noise-corrected energy distances $R_{ij}$ are interpreted as outlier scores, {since large $R_{ij}$ imply that an event's posterior distributions differ significantly from its surrounding events' distributions.} We summarize the results, sorted by the noise-corrected $k$-NN energy distance $\bar R_{k = 25}$, in Table \ref{tab:energyoutliers}. The bar refers to the averaged noise-corrected energy distance, where $k$ indicates the number of NNs used.
\begin{table*}[tbp]
    \centering
    \caption{
        Strongest outlier candidates ranked by the $k$-NN score $\bar{R}_{k=25}$. Larger values indicate greater dissimilarity between posterior distributions. GW190521 is included as a previously identified outlier, and GW240925 as the event associated with the Low Mass Bridge group. \textit{Italic} numbers in parentheses give the rank under the respective score.
    }
    \label{tab:energyoutliers}
    \begin{tabular}{lccccccccc}
        \toprule
        & GW231123 & GW241011 & GW241110 & GW241113 & GW250114
        & $\cdots$ & GW240925 & $\cdots$ & GW190521 \\
        \midrule
        $\bar{R}_{k=25}$ &
        481 & 404 & 256 & 242& 193 & & 143 \textit{(9)} & & 128 \textit{(12)} \\
        $R_{k=1}$ &
        276 \textit{(1)} & 275 \textit{(2)} & 90.5 \textit{(4)} & 129 \textit{(3)} & 81.3 \textit{(5)} & & 32.0 \textit{(21)} & & 54.8 \textit{(10)} \\
        \bottomrule
    \end{tabular}
\end{table*}

The NN score ($R_{k=1}$) focuses on locally disconnected events, while the $k$-NN score ($\bar R_{k=25}$) takes into account the broader environment around each event. We therefore refer to the two scores as ``local'' and ``global''. Irrespective of the exact energy distance interpreted as the outlier score, the events that make up the single-event groups in the UMAP embedding consistently rank among the highest outlier scores. GW231123 ranks highest under both scores. GW241011 is next for both local and global scores. GW241110 seems more globally separate than on a local level, given that it switches rank with GW241113 depending on the score.

Not all highly ranked outliers, however, are identified as separate groups in the UMAP embedding. In particular, neither GW241113 nor GW250114 (ranked fourth and fifth) appear as single-event groups in UMAP. In the fiducial embedding, GW241113 is primarily located at the bottom of the Intermediate Mass group. It seems that in terms of clustering, it can be consistently and robustly placed near other similar events. The driving factor of the outlier ranking could be its high and precise effective inspiral spin $\chi_\mathrm{eff} = 0.50^{+0.11}_{-0.11}$ (90\% CI). This is quite similar in $\chieff$ to GW241011; however, GW241113 is more massive, in particular for the secondary BH ($m_2^\mathrm{GW241113} \approx 3\times m_2^\mathrm{GW241011}$){, placing it into the Intermediate Mass group in terms of mass}. GW250114 is the highest SNR event to date, resulting in small error bars on all its GW parameter posteriors, making it a special event. This is reflected not only by its outlier scores but also by its position at the High Mass group edge in the UMAP embedding space. In the membership analysis, described in Section \ref{subsubsec:softmembership}, we do not find any meaningful soft versus hard label disagreement or sample spread (two of 400 samples for both GW241113 and GW250114).

GW240925 ranks ninth for the global energy distance score, but only 21st for the local score. This is in reasonable agreement with the fiducial UMAP embedding, where GW240925 forms the Low Mass Bridge group in between the Extreme Low Mass and Low Mass groups: its close proximity to neighboring low-mass events (most notably GW230627 in the Extreme Low Mass group) yields a comparatively moderate local outlier score relative to the other single-event groups, while its separation from the broader low-mass bulk evaluated over $k=25$ neighbors is reflected in its higher global rank. Lastly, GW190521's intermediate outlier scores agree well with the UMAP results, where we observe it as a single-event group sometimes, but not in the majority of cases. Note that the raw energy distance of GW190521 ranks third, due to its broad posterior. Although it still represents a special GW event, its outlier status in GWTC-5.0 is less pronounced given these UMAP and outlier ranking results. Given these findings, we conclude that GW231123, GW241011, and GW241110 are the most robust outliers we find, while GW240925 seems primarily separated by its tightly constrained parameters in a sparsely populated region between the Extreme Low Mass and Low Mass groups.

\subsection{The \texorpdfstring{$q$-$\chi_\mathrm{eff}$}{q-chieff} Correlation Within Groups} \label{subsec:ChieffDegeneracy}

\begin{figure}[!htbp]
    \centering
    \includegraphics[width=0.48\textwidth]{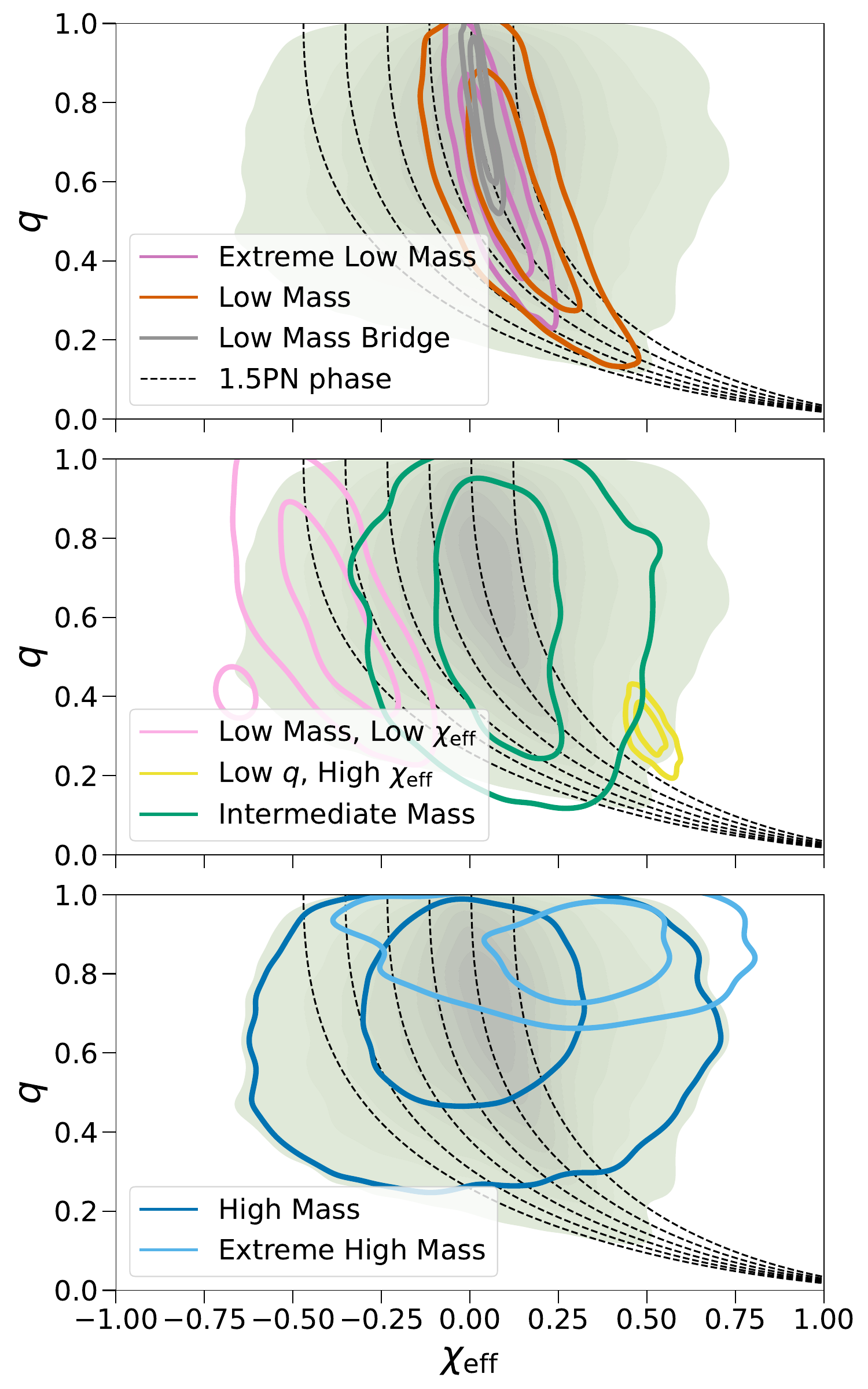}
    \caption{KDE of each group in the $q$ vs. $\chieff$ plane. The light green background indicates the overall population. The black dashed lines show the expected lines of degeneracy that follow from PE. Each panel shows the group-level KDE, from the lowest masses at the top to the highest masses at the bottom.}
    \label{fig:qchieff}
\end{figure}

Spins may be tell-tale signs of different formation channels \cite{Mapelli2021HandbookChapterFormationChannels}. In Figure \ref{fig:qchieff} we plot the density contours of the PE samples for $q$ and $\chieff$ per group. The figure includes lines along which event posterior estimates should be degenerate on an event-by-event basis. The degeneracy comes from the calculation of the BBH phase correction terms in $q$ and $\chieff$, where the leading-order correction term of the 1.5PN coefficient has the following interdependence between these two parameters \cite{Baird2013PEDegeneracy}:

\begin{align}
    \Delta \psi_{1.5} = \left[\frac{(1+q)^2}{q}\right]^{3/5}\left[\left(113 - \frac{76q}{(1+q)^2}\right)\frac{\chieff}{128} - \frac{3\pi}{8}\right]
\end{align}
Here, the anti-symmetric spin, $\chi_\mathrm{a} = (a_1\cos\tau_1 - a_2\cos\tau_2)/2$ has been omitted, assuming that its contribution is negligible. A degeneracy could therefore arise from PE only rather than from a true astrophysical correlation between parameters.

Events with smaller masses follow the degeneracy more closely than higher mass events \cite{Callister2021qchieff}. This is expected, given that lower mass binaries spend significantly more time in the inspiral phase within the detectable LVK bands. Therefore, PE of these events is dominated by the inspiral signal, rendering the known $q$-$\chieff$ degeneracy more pronounced for low-mass events than for high-mass events. On the other hand, higher-mass event contours, such as those for GW231123, cut across the PE degeneracy lines rather than following them, and the posterior distribution of the High Mass group does not follow the degeneracy lines.

\subsection{Hierarchical Population Inference}
\label{subsec:bayesian_popinf}

The group-level posterior distributions in Figure \ref{fig:qchieff} show that the anti-correlation between $q$ and $\chieff$ weakens for larger mass events. However, the PE samples used to display the density contours in Figure \ref{fig:qchieff} are affected by the $q$--$\chieff$ PE degeneracy. We therefore use hierarchical Bayesian population inference to determine whether the same trends remain after accounting for measurement uncertainty and detector selection effects. Here we use the original PE samples rather than the reweighted UMAP inputs, and weight each sample by the population density divided by its PE prior (see Eq. \eqref{eq:hbi_likelihood}). As for UMAP, the PE prior is thus divided out, but it is replaced by the population model $p(\theta|\Lambda)$. We closely follow the analysis of \cite{Amsellem2026UMAP}, updated to the GWTC-5.0 catalog and population models and to the group structure identified here.

To enable hierarchical Bayesian inference, we need to correct for selection effects (here referring to missing event detections, i.e., the first effect mentioned in Section \ref{subsec:preprocessing}). This correction is typically done using the injection campaigns, which mimic real GW searches with a known set of GW parameters; thus, the detected injections precisely track the selection function. We therefore need to be able to group events in the injection campaign data as in our fiducial UMAP/HDBSCAN grouping of the GWTC-5.0 catalog. A straightforward mapping of the group label assignment to injection data points is not available with UMAP/HDBSCAN. Similar to other works \cite{KishoreRoy2025Crisis, Ray2025NoGapButPeakLowEnd, Amsellem2026UMAP} we thus analyze chirp-mass regions, motivated by the UMAP/HDBSCAN-identified groups. We minimize the splitting of individual events' posterior samples across chirp-mass regions {and exclude events with fewer than 80\% of their samples in only one chirp-mass region}. The resulting chirp-mass partitioning has three major regions (resembling the Low Mass, Intermediate Mass and High Mass groups), one small very low-mass region (resembling the Extreme Low Mass group) and the single-event region of GW231123. Chirp mass provides a natural coordinate for this purpose because it is the main parameter driving the separation between the major groups. We define:

\begin{align}
    \mathcal{R}_1 &: \chpm < 6.27  \ \ms, \nonumber\\
    \mathcal{R}_2 &: 6.27 \ \ms \leq \chpm < 10.44 \ \ms, \nonumber\\
    \mathcal{R}_3 &: 10.44 \ \ms \leq \chpm < 18.38 \ \ms, \nonumber\\
    \mathcal{R}_4 &: 18.38 \ \ms \leq \chpm < 87.15 \ \ms , \nonumber\\
    \mathcal{R}_5 &: \chpm \geq 87.15 \ \ms.
\end{align}

We perform the population analysis in two stages. We first fit the full GWTC-5.0 BBH catalog with a standard population model without an intrinsic $q$--$\chieff$ correlation. The primary-mass distribution is described by a \textsc{Broken Power Law + 2 Peaks} (\textsc{BPL+2P}) model, the mass ratio $q$ by a power law, and the redshift evolution by a power law in $(1+z)$, following the fiducial parameterized GWTC-5.0 population analysis \cite{GWTC5Population}. Instead of a spin-component model, we model $\chieff$ directly. {This enables us to infer whether the correlation between $q$ and $\chieff$ varies for different chirp-mass groups.} We use a truncated Gaussian for $\chieff$ whose mean and width are inferred from the data, but whose distribution is independent of $q$.

The componentwise posterior medians of the mass and redshift hyperparameters from this first-stage fit are then fixed for the correlation analysis, in which we fit a modified $q$-dependent spin model to the individual chirp-mass regions. We test that the componentwise medians closely reproduce a full joint global fit of the model parameters. In Section \ref{subsec:caveats}, we compare the componentwise medians with the maximum-likelihood point. Following \cite{Amsellem2026UMAP}, we replace the power-law mass-ratio model of the first stage with a conditional Gaussian in $q$ and allow both the location and width of the truncated normal $\chieff$ distribution to vary with $q$. The full model definitions with normalization and tapering for the masses are shown in Appendix \ref{app:population_modeling}, while we list the functional forms for $q$ and $\chieff$ here:

\begin{align}
    p(q | m_1) &\propto \mathcal{N}_{[0,1]}(q_0, \sigma_{q_0}) \\
    p(\chieff|q,\Lambda_\chi) &= \mathcal{N}_{[-1,1]} \left[\chieff | \mu_\chi(q), \sigma_\chi(q) \right] \\
    \mu_\chi(q) &= \mu_{\chi,0} + \alpha_\chi(q-0.5) \\
    \log_{10}\sigma_\chi(q) &= \log_{10}\sigma_{\chi,0} + \beta_\chi(q-0.5)
\end{align}
{where we introduced the model parameters $\mu_{\chi}(q) \equiv \mu_{\chieff}(q)$ describing the mean effective inspiral spin, and the width of the $\chieff$ distribution, $\sigma_{\chi}(q) \equiv \sigma_{\chieff}(q)$. $\alpha_\chi$ and $\beta_\chi$ denote the slopes of the (log-)linear correlation models, and $\mu_{\chi,0}$ and $\log_{10}\sigma_{\chi,0}$, are y-intercepts at $q=0.5$.}

In the second-stage fits to individual regions, only the model parameters concerning the $q$ distribution and the $q$ dependence of $\chieff$ are varied; the fixed mass and redshift model parameters are common to all regions. This construction allows differences between the regions to be associated directly with their mass-ratio and effective-spin populations and avoids fitting model parameters that cannot be constrained with the individual regions (e.g., fitting the low-mass peak with the high-mass region).

The Extreme Low Mass region ($\mathcal{R}_1$) contains samples from only four events. We therefore do not attempt to use this region to constrain the full $q$--$\chieff$ correlation model, as it contains more model parameters than distinct events in this group. We instead only infer the mean and width of its $\chieff$ and $q$ distribution. Similarly, the Extreme High Mass UMAP group is only populated by GW231123 and is not treated as an {independent population fit. We only show its event-level posterior samples where applicable}.

The hierarchical likelihood, the baseline (stage 1) and correlation (stage 2) population models, and the treatment of the selection function are described in more detail in Appendix \ref{app:population_modeling}. The full-population baseline fit is consistent with the corresponding GWTC-5.0 population results \cite{GWTC5Population}, despite the slightly different modeling approach with respect to the spins. The posterior medians of each common population parameter are within the 50\% CI of the LVK results. A single exception is the ${\sim} 10 \ \ms$ primary-mass peak width, which we infer to be $\sigma_1 = 0.24^{+0.40}_{-0.18} $, while the LVK finds $\sigma_1 = 0.78^{+0.57}_{-0.29}$. We focus below on group-specific marginalized distributions of $q$ and $\chieff$. Furthermore, we investigate whether the evolution of $q$ and $\chieff$ suggested by the posterior density plots in the UMAP groups (see Figure \ref{fig:qchieff}) remains after population inference.

\begin{figure}[!htbp]
    \centering
    \includegraphics[width=0.48\textwidth]{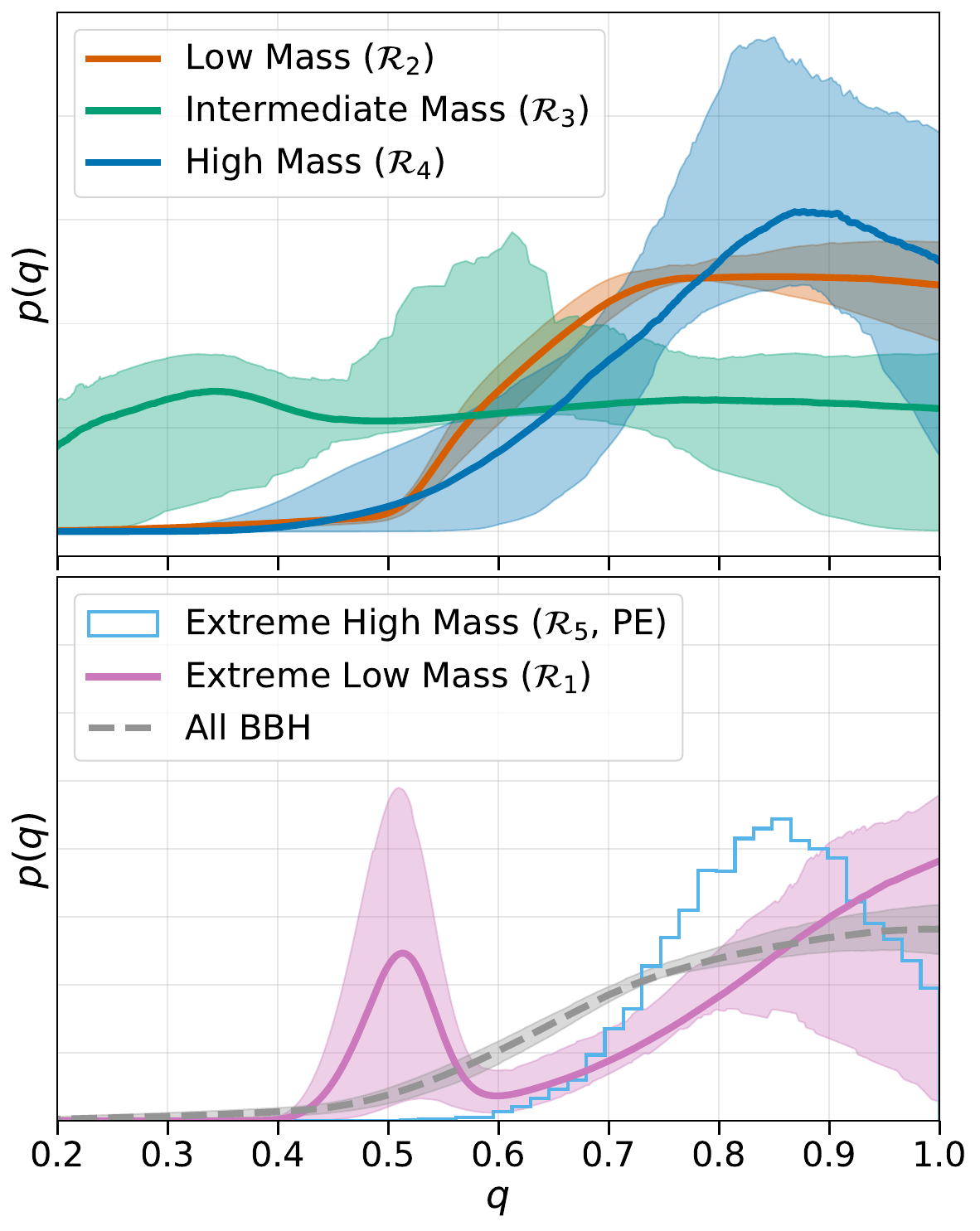}
    \caption{Marginal distribution for mass ratio $q>0.2$ for each chirp-mass region. Thick lines denote the medians, while the bands cover the 90\% credible intervals. For the Extreme High Mass single-event region (GW231123) we only plot the distribution of the posterior samples.}
    \label{fig:qmarginal}
\end{figure}

\begin{figure}[!htbp]
    \centering
    \includegraphics[width=0.48\textwidth]{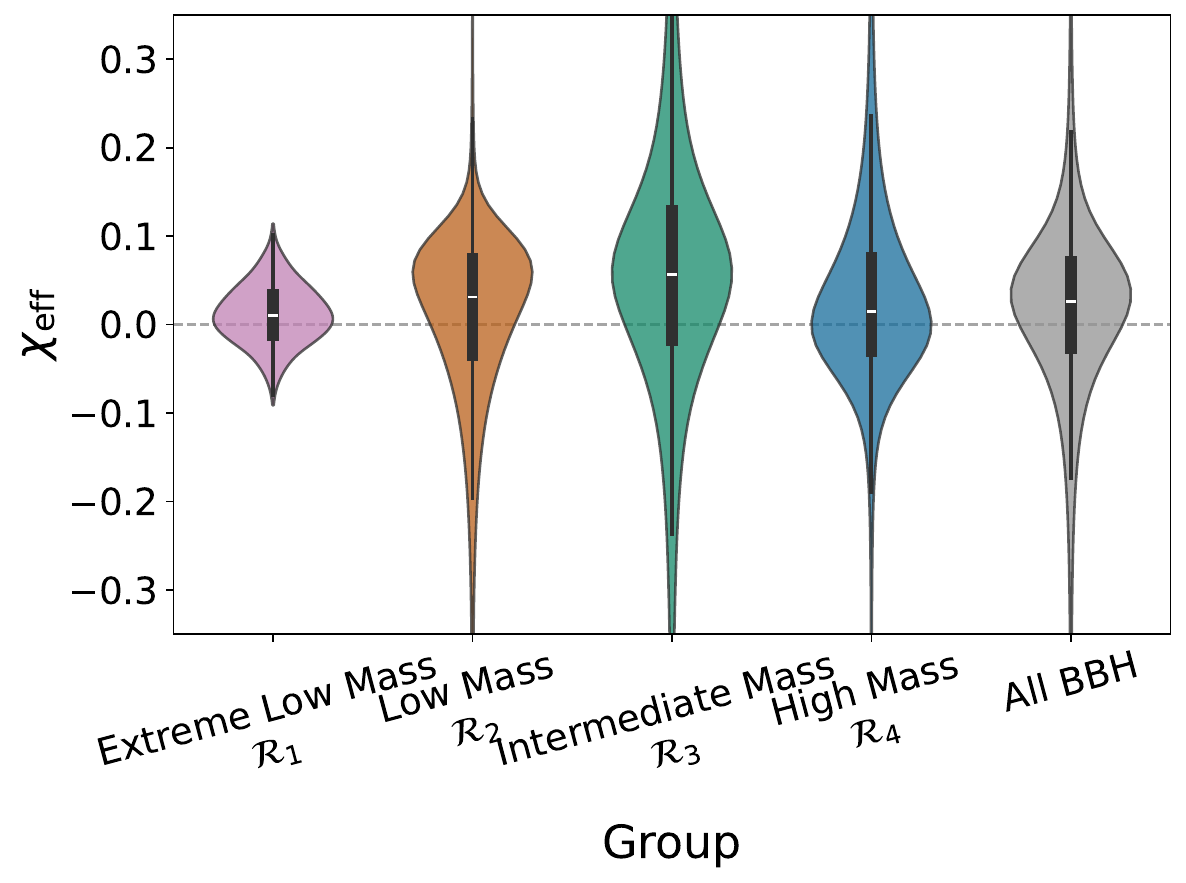}
    \caption{Violin plots of the distribution of the effective inspiral spin $\chieff$ for each chirp-mass region. Horizontal white bars indicate the medians, the thick vertical black line denotes the interquartile region (IQR), and the thin vertical black line shows the 1.5IQR whiskers.}
    \label{fig:chieffmarginal}
\end{figure}

In Figures \ref{fig:qmarginal} and \ref{fig:chieffmarginal}, we display the marginalized probability distributions of $q$ and $\chieff$. Bands are colored by chirp-mass region. We marginalize over all free stage-2 parameters, holding the global stage-1 parameters fixed at their componentwise medians. We also summarize all the inference results in Table \ref{tab:HBIResults}. Most regions have very little density in $q$ below $q=0.4$, which is expected given the few events in that regime. However, the chirp-mass region corresponding to the Intermediate Mass group ($\mathcal{R}_3$) is substantially broader than other chirp-mass regions and shows significant support down to $q = 0.2$. By contrast, the low ($\mathcal{R}_2$) and high ($\mathcal{R}_4$) chirp-mass regions prefer nearly equal-mass binaries. {The low chirp-mass region plateaus at $q\approx 0.85$--$0.95$ and} drops off most steeply at low mass ratios, essentially vanishing below $q \simeq 0.55$. The extreme low chirp-mass region ($\mathcal{R}_1$) is weakly constrained, consisting of only four events. The mass-ratio distribution has a primary peak at $q\approx 1$ and a secondary peak near $q \approx 0.51$.

\begin{table*}[!t]\centering
\caption{Summary of the fiducial two-stage hierarchical Bayesian population inference for UMAP-motivated chirp-mass regions and the full catalog. We report medians and 5th--95th percentile credible intervals for the marginalized mass ratio $q$ and effective inspiral spin $\chieff$, together with the mean-spin slope $\alpha_\chi$, log-width slope $\beta_\chi$, and the posterior probabilities $P(\alpha_\chi > 0)$ and $P(\beta_\chi < 0)$. Note that 5 events straddling $\mathcal{R}_3$ and $\mathcal{R}_4$ and GW231123 are excluded from the region-specific fits. \label{tab:HBIResults}}
\begin{ruledtabular}\begin{tabular}{lccccccc}
  \multicolumn{1}{c}{Chirp-Mass Region} & \multicolumn{1}{c}{$N_\mathrm{events}$} & \multicolumn{1}{c}{$q$} & \multicolumn{1}{c}{$\chieff$} & \multicolumn{1}{c}{$\alpha_\chi$} & \multicolumn{1}{c}{$P(\alpha_\chi > 0)$} & \multicolumn{1}{c}{$\beta_\chi$} & \multicolumn{1}{c}{$P(\beta_\chi < 0)$} \\
\hline
Extreme Low Mass ($\mathcal{R}_1$) & 4 & $0.84^{+0.14}_{-0.36}$ & $+0.01^{+0.05}_{-0.05}$ & $0$ (fixed) & --- & $0$ (fixed) & --- \\
Low Mass ($\mathcal{R}_2$) & 51 & $0.80^{+0.18}_{-0.23}$ & $+0.03^{+0.09}_{-0.21}$ & $+0.42^{+0.23}_{-0.22}$ & $>0.99$ & $-2.18^{+0.63}_{-0.75}$ & $>0.99$ \\
Intermediate Mass ($\mathcal{R}_3$) & 27 & $0.61^{+0.35}_{-0.38}$ & $+0.06^{+0.28}_{-0.28}$ & $+0.03^{+0.58}_{-0.36}$ & $0.57$ & $+1.92^{+1.62}_{-1.79}$ & $0.04$ \\
High Mass ($\mathcal{R}_4$) & 171 & $0.83^{+0.15}_{-0.25}$ & $+0.01^{+0.22}_{-0.12}$ & $-0.34^{+0.38}_{-0.40}$ & $0.07$ & $-2.44^{+1.20}_{-1.20}$ & $>0.99$ \\
\hline
All BBH & 259 & $0.81^{+0.17}_{-0.29}$ & $+0.03^{+0.14}_{-0.19}$ & $+0.13^{+0.21}_{-0.19}$ & $0.85$ & $-1.70^{+0.50}_{-0.65}$ & $>0.99$ \\
\end{tabular}\end{ruledtabular}
\end{table*}

Turning to the marginalized effective inspiral spins (Fig. \ref{fig:chieffmarginal}), the distribution of the extreme low chirp-mass region ($\mathcal{R}_1$) is narrow and slightly positively offset. At slightly larger masses, the low chirp-mass region ($\mathcal{R}_2$) reaches its maximum around $\chieff \approx 0.07$, with an extended negative tail. $\mathcal{R}_3$'s Intermediate mass distribution is broadest among all regions. At high chirp masses, the distribution is centered near zero and has a larger positive than negative tail.

Note that the inference is conditioned on fixing the first-stage (global fit) population model parameters. In particular, the low-mass results for $p(q)$ are influenced by the low-mass tapering on $m_2$, in addition to the small-number statistics of the extreme low chirp-mass region. Suppressing the smallest secondary masses in a fixed chirp-mass interval favors equal-mass binaries, i.e., larger $q$. The other chirp-mass regions lie largely (or exclusively) above the $m_2$ tapering cutoff ($m_{2,\mathrm{low}} \simeq 3.44 \ \ms$). Therefore, these are better behaved in $p(q)$.

\begin{figure}[!htbp]
    \centering
    \includegraphics[width=0.48\textwidth]{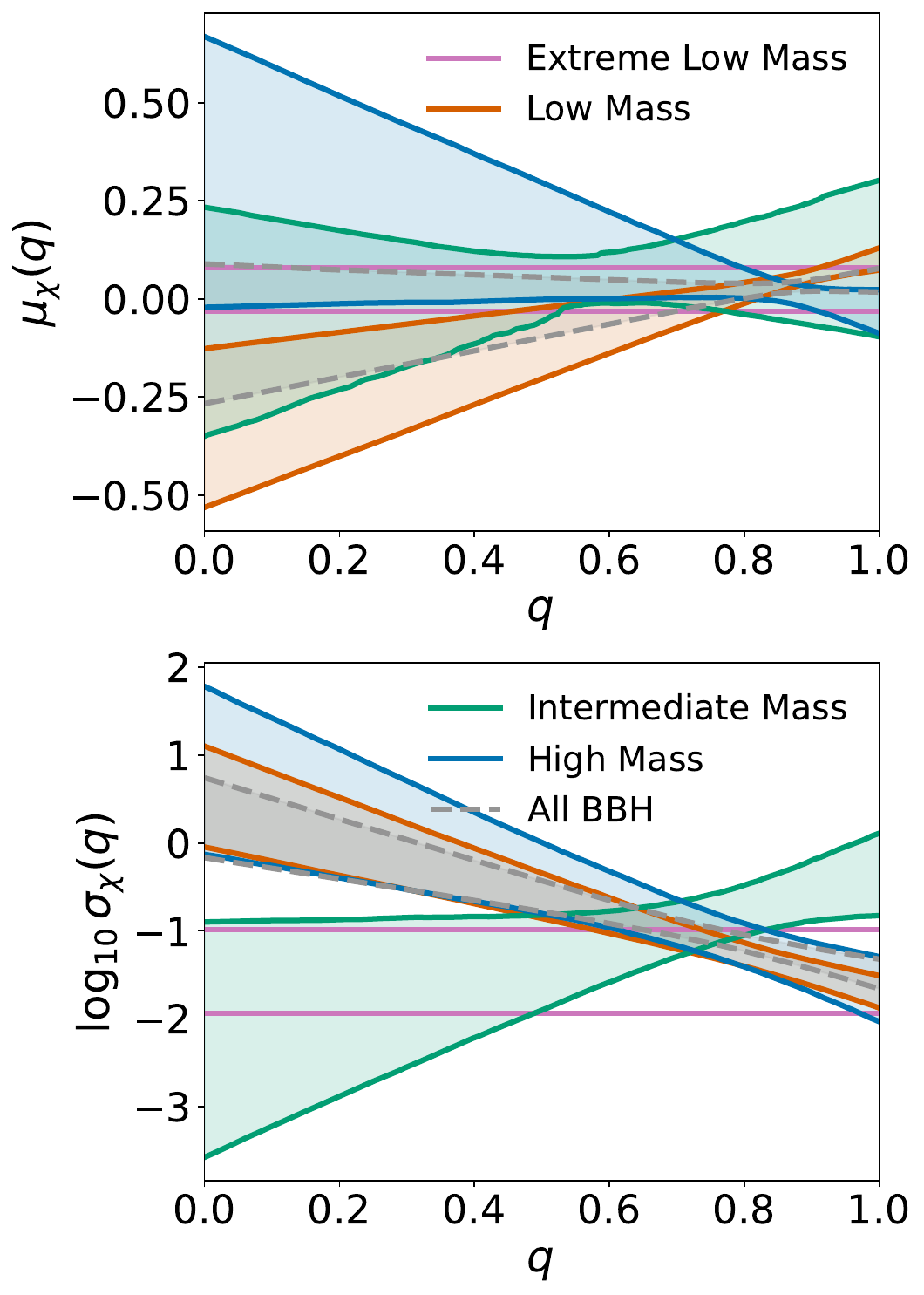}
    \caption{Marginalized 90\% credible bands for the effective inspiral spin parameters at different mass ratios and colored by UMAP-motivated chirp-mass regions. \emph{Top:} 90\% credible bands of the mean effective inspiral spin, $\mu_\chi(q)$. \emph{Bottom:} 90\% credible bands of the log-width of the effective inspiral spin, $\log_{10} \sigma_\chi(q)$.}
    \label{fig:qchieff_hbi}
\end{figure}

We show the 90\% credible bands for the mean effective inspiral spin, $\mu_{\chi}(q)$, and its width, $\sigma_{\chi}(q)$, {as functions of $q$} for each region fit in Figure \ref{fig:qchieff_hbi}. The other model parameters have been marginalized, with the primary-mass and redshift model parameters fixed to their stage-1 componentwise medians as above.

The mean effective inspiral spin $\mu_\chi(q)$ is consistent with no evolution for the combined ``All BBH'' fit. However, individual chirp-mass regions reveal a {mass-dependent trend} from a positive slope for the low-mass regime to a negative slope at high masses. These trends largely cancel in the global catalog fit. Comparing the fraction of posterior samples with a positive slope, we find that the low chirp-mass region strongly favors a positive correlation. The transition toward higher masses preferring a negative correlation already manifests in the intermediate chirp-mass region, which is consistent with no evolution with $q$. The high chirp-mass region has $P_{\mathcal{R}_4}(\alpha_\chi < 0) = 0.93$, favoring an anti-correlation between the two parameters. The 90\% CI of the low and high chirp-mass regions separate for $q\lesssim 0.6$ and $q\gtrsim 0.90$, {though we note again there is little population information for these subpopulations at $q \lesssim 0.6$}. We further discuss the physical and modeling contributions to this mass-dependent crossing in Sections \ref{subsec:qchieff_discussion} and \ref{subsec:caveats}.

Meanwhile, we find significant evidence for an evolution of the width of the $\chieff$ distribution. The low and high chirp-mass regions both show a clear anti-correlation between $\log_{10}\sigma_\chi(q)$ and $q$ in Figure \ref{fig:qchieff_hbi}. This is also supported by the inferred slope of the linear correlation model (see Table \ref{tab:HBIResults}). Combining all events closely tracks these two regions. However, for the intermediate chirp-mass region the evolution of the $\chieff$ width is weakly constrained and consistent with a positive slope. Across the low and high chirp-mass regions, but not the intermediate masses in $\mathcal{R}_3$, we find $P(\beta_\chi < 0) \geq 0.99$. This establishes that there is strong evidence for a widening of the $\chieff$ distribution toward unequal mass ratios outside the intermediate-mass range.

\section{Discussion} \label{sec:discussion}

In the following, we connect the data-driven clusters to astrophysical formation channels, discussing each group together with the corresponding marginalized mass ratio and effective inspiral spin distributions from our hierarchical Bayesian inference (see Section \ref{subsec:bayesian_popinf}). We note that the comparisons including the UMAP-identified groups directly should be interpreted qualitatively as {suggestions rather than clear indications of distinct astrophysical populations}. This is because our reweighting procedure does not account for selection effects in the same way as most population studies do. However, the hierarchical Bayesian inference of the UMAP-motivated chirp-mass regions follows the traditional population analysis framework and treats selection effects in the same way as other population studies.

\subsection{Relating UMAP/HDBSCAN Groups to Formation Channels} \label{subsec:UMAPdiscussion}

\begin{figure*}[!htbp]
    \centering
    \includegraphics[width=\textwidth]{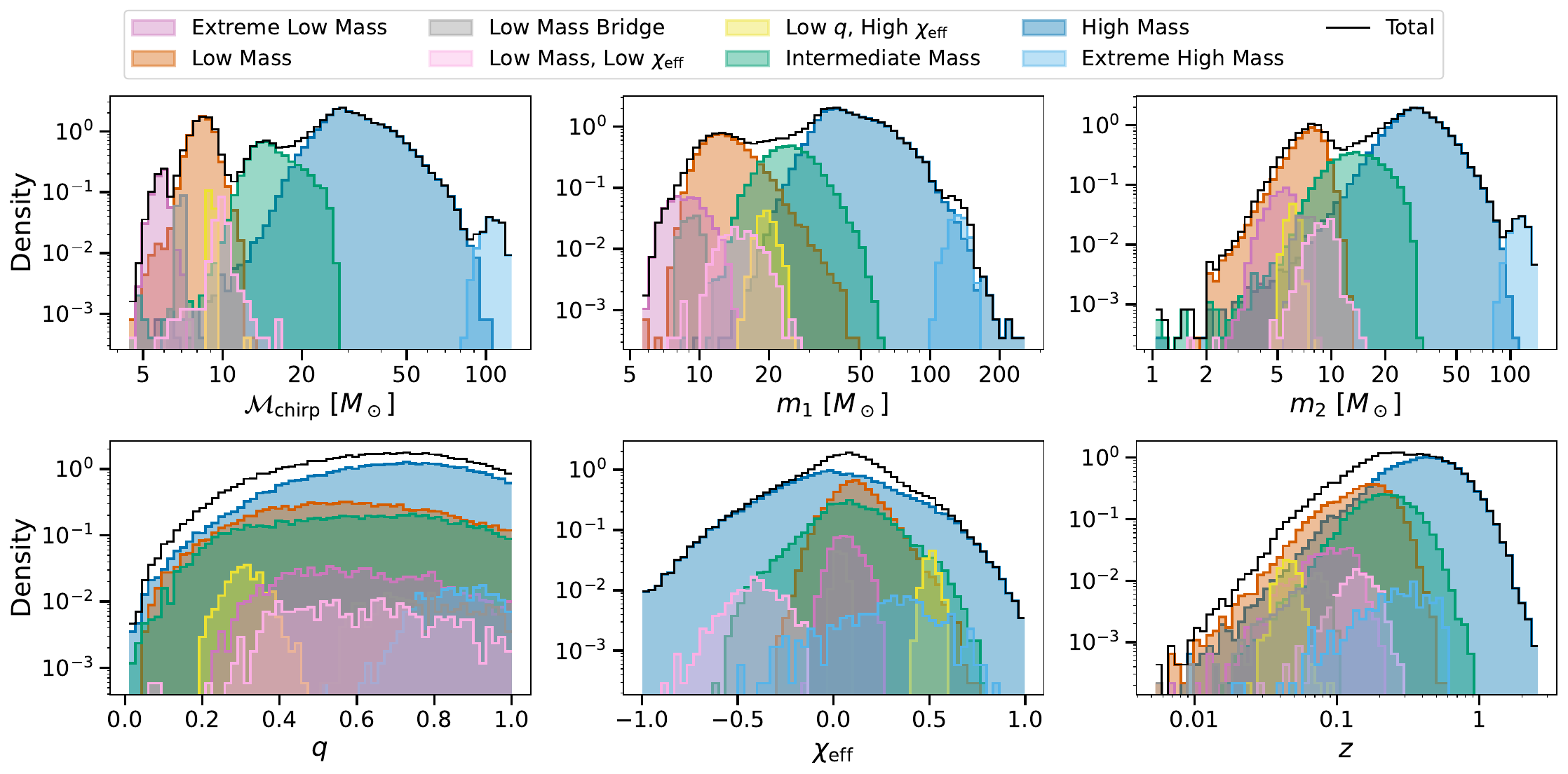}
    \caption{Parameter distributions by group. All plots use a logarithmic density axis, allowing smaller groups to remain visible while retaining the relative density differences between groups. We see the three large groups in relatively distinct regions of the parameter space with some overlap between the Intermediate Mass and High Mass groups, while the Low Mass group is well separated, most prominently for the chirp mass $\chpm$.}
    \label{fig:groupdistributions}
\end{figure*}

As a companion visualization to Table \ref{tab:GroupIntervals}, we show the distribution of the parameters of each group in Figure \ref{fig:groupdistributions}. We recognize trends and structure similar to what has been reported in previous population studies. In addition, we also uncover new possible groups and recover distinct mass-ratio and spin behaviors that complement recent GWTC-5.0 population studies \cite{GWTC5Population,Flanagan2026TransitionsInQandChieff}.

\subsubsection{Low Mass Groups}
The Extreme Low Mass group emerges as disjoint from the Low Mass group in terms of chirp mass. With only four events, it is at most a hint of a feature below the ${\sim}10 \ \ms$ peak, at $\chpm \sim 5.8 \ \ms$. Parametric models with two peaks in the mass spectrum cannot represent such a feature. Using GWTC-4.0 data, Ref. \cite{Legred2026LowMassSN} reports that excluding two events (GW190924 and GW230627) sharpens the ${\sim}10 \ \ms$ peak and considers that these two events may belong to a distinct subpopulation with secondary masses $\lesssim 5$--$6 \ \ms$. Both of these events primarily sit in our Extreme Low Mass group identified by UMAP/HDBSCAN. Our sample of confident BBH detections excludes tentative NSBH mergers that might otherwise contribute to the Extreme Low Mass group. While this feature is based on only four GW mergers, it is one of the most consistently recovered groups across many different seeds and hyperparameters.

The marginalized effective inspiral spin distribution from the hierarchical inference (see Table \ref{tab:HBIResults}) for the extreme low chirp-mass region is broadly consistent with the posterior samples ($\chieff = 0.06^{+0.13}_{-0.10}$) of the Extreme Low Mass group. Both peak at mildly positive $\chieff$ and are relatively narrow. The inferred mass-ratio distribution is broad but bimodal, while the posterior samples do not show a clear bimodality. We note again that the inference remains sensitive to small-number statistics and the stage-1 low-mass taper. This low-mass taper can also affect the inferred mean $\chieff$ through the 1.5PN degeneracy, whereby high mass ratios favor lower values of $\chieff$.

A possible astrophysical interpretation of the Extreme Low Mass group is that it represents the low-mass, partial fallback-dominated tail of first-generation (1G+1G) BBHs. Their low but positively offset $\chieff$ distribution and broad $q$ distribution are consistent with an isolated field channel \cite{Mapelli2020Formation,Bavera2021MT,Roulet2021Chieff,Amsellem2026UMAP,GallegosGarcia2026QLowMass}. All four events contributing to this group have component masses below the ${\sim} 10 \ \ms$ peak. In the isolated binary evolution channel, the lowest-mass BBHs are often associated with common-envelope evolution or higher-metallicity progenitors leaving lighter pre-supernova cores behind due to their stronger stellar winds. Other formation channels have also been suggested to contribute to this mass region of $\mathcal{M}_\mathrm{chirp} \lesssim 6.3 \ \ms$, including dynamical hardening of low-mass primordial binaries or isolated triples \cite{Mapelli2021HandbookChapterFormationChannels}. In the plausible 1G+1G stellar-collapse picture, one proposed mechanism for these very light BHs is partial fallback during a core-collapse supernova \cite{Fryer2012,Schneider2020,Schneider2023,Maltsev2025}. The partial fallback scenario describes a weak or delayed explosion so that the stellar envelope is not completely expelled. The resulting infalling material pushes the proto-neutron star above the maximum neutron star mass, and a light BH is formed. Both Ref. \cite{Schneider2023} and Ref. \cite{Willcox2026} predict a contribution of fallback-formed BHs just above ${\sim} 5 \ \ms$. This is in very good agreement with the masses of our Extreme Low Mass group. However, the chirp-mass distribution predicted in \cite{Willcox2026} does not resolve a separate peak below the main low-mass peak, but absorbs these systems into its tail.

In chirp mass, the Low Mass Bridge group lies between the Extreme Low Mass and Low Mass groups. It is populated solely by samples of GW240925. Its parameters do not differ markedly from those of the Low Mass or Extreme Low Mass events, so it likely forms a separate chirp-mass group due to tight parameter distributions.

At slightly higher masses lies the Low Mass group. There is no overlap between the 90\% $\chpm$ CI of the Low Mass group and that of the next largest group, the Intermediate Mass group. The Low Mass group aligns with the consistently reported low-mass peak near $m_{1,2} \sim 10\ \ms$ (see, e.g., \cite{Edelman2022, GWTC3Population, GWTC5Population, GWTC6Population}). Although it may not be the sole contributor to the peak found in population inference, it represents the dominant component among the low-mass groups identified by UMAP/HDBSCAN. Its pooled medians of $m_1$ and $m_2$ lie at $m_1 \sim 13 \ \ms$ and $m_2 \sim 7.4 \ \ms$, respectively, which is a larger peak separation than in most population analyses. The median primary mass is also slightly larger than what is often found. This may result from our selection-effect reweighting, which shifts masses roughly uniformly toward slightly larger values, and the fact that we are looking at the detected population rather than astrophysical.

The Low Mass group likely comprises the first-generation BBH mergers formed through direct collapse. Both the posterior samples ($\chieff = 0.11^{+0.23}_{-0.19}$) and the hierarchical inference favor small, positively offset effective inspiral spins. This is consistent with an isolated field binary origin, with potential contributions from common-envelope (CE) evolution and stable mass transfer (SMT) \cite{vanSon2022WeightyMatter, Godfrey2023CosmicCousins, Flanagan2026TransitionsInQandChieff, GWTC5Population, Maclean2026TwinPeaks, GWTC6Population}. Both CE and non-mass-ratio-reversed SMT models usually predict $p(q)$ in the ${\sim} 10 \ \ms$ overdensity to peak away from unity \cite{Chen2026SMTqRelation,Godfrey2026SMT10Msun,GallegosGarcia2026QLowMass}. We find this only in the posterior samples, which peak mildly at $q \approx 0.58$. In contrast to the pooled samples, the inference marginal posterior drops off sharply below $q \simeq 0.55$ for the low chirp-mass region. Our inference result is also consistent with Ref. \cite{GWTC5Population}, which finds inconclusive evidence in GWTC-5.0 for a peak of $p(q)$ below $q = 1$ in the ${\sim} 10 \ \ms$ mass region. This is in agreement with recent population synthesis suggesting that the ${\sim} 10 \ \ms$ mass peak may also contain a significant mass-ratio-reversed subpopulation peaking near $q \approx 0.7$ \cite{Maclean2026TwinPeaks}. In contrast to \cite{Chen2026SMTqRelation,Godfrey2026SMT10Msun,GallegosGarcia2026QLowMass}, the non-mass-ratio-reversed SMT binaries' mass-ratio distribution rises continuously and peaks at $q\approx 1$ in \cite{Maclean2026TwinPeaks}. This result is more consistent with our inference findings, yet, as noted in Section \ref{subsec:bayesian_popinf}, the inference results may be biased high in terms of $q$ due to the low-mass tapering. Dynamical formation of BBHs in young massive clusters has also been suggested to contribute to the $\sim 10 \ \ms$ peak \cite{Ye2026ClusterChannel}. These systems may also account for the extended negative tail we see in the distribution of $\chieff$.

\subsubsection{The Intermediate Mass Group}
At slightly larger masses, we find a small peak in the chirp mass spectrum, populated nearly exclusively by the Intermediate Mass group ($\chpm = 15.2^{+7.4}_{-3.3} \ \ms$, see Figure \ref{fig:groupdistributions}). The primary mass median of the Intermediate Mass group is $m_1 \simeq 24 \ \ms$, although this is not clearly distinguished as a peak in primary mass in Figure \ref{fig:groupdistributions}. Other (also weakly modeled) approaches, such as that of \cite{Callister2024ParameterFreeTour}, similarly find a flat evolution of the primary and secondary mass spectrum in this range. The location of the chirp-mass peak is consistent with a similar feature reported in \cite{Edelman2023} and matches the second chirp-mass peak ($\chpm \sim 14 \ \ms$) predicted by \cite{Schneider2023} {from a bimodal BH birth-mass distribution}. Low-metallicity systems in \cite{Schneider2023} extend the chirp-mass tail to masses beyond $\chpm \sim 20 \ \ms$, in agreement with our Intermediate Mass group. {Using rapid population synthesis of isolated binaries with this bimodal birth-mass scenario,} \cite{Willcox2026} {predict a trimodal BBH chirp-mass spectrum below ${\sim}30 \ \ms$. In this context, mergers arise from low+low, mixed, and high+high-mass BBHs, separated by troughs in the mass spectrum. Qualitatively, this fits our three large groups, but the peak/trough locations} only partially match our results: the trough {in the chirp-mass spectrum} separating the Low Mass group from the Intermediate Mass group is reproduced at around $\chpm \sim 11\ \ms${, followed by a second peak around $\chpm \sim 12-13 \ \ms$. This is slightly below our Intermediate Mass group peak, which instead falls} exactly at the location where \cite{Willcox2026} predict {the second dearth} of mergers. A trimodal chirp-mass spectrum {as predicted in \cite{Willcox2026}} below ${\sim} 30 \ \ms$ can thus not fully be mapped onto our groups.

We surmise that multiple formation channels could contribute to this relatively broad regime. For isolated binaries, stable mass transfer likely overtakes common-envelope evolution at $m_1 \gtrsim 20 \ \ms$ \cite{vanSon2022WeightyMatter}. At these masses, non-mass-ratio-reversed stable mass transfer leads to asymmetric mass ratios in a wide range of $ q \sim 0.4 - 0.7$ and a tight spin distribution \cite{Olejak2020Inequality,Bavera2021MT, vanSon2022NoPeaksWOValleys, Chen2026SMTqRelation, Godfrey2026SMT10Msun, GallegosGarcia2026QLowMass, Maclean2026TwinPeaks}. Interestingly, we find the marginal density in $q$ to be flat and extend down to $q\approx 0.2$. In addition, the positive correlation of the width of the effective inspiral spin, $\log_{10}\sigma_{\chi}(q)$, favors a tight $\chieff$ distribution at low mass ratios. This formation history offers a viable origin for the low-$q$ tail, also shown as the ``horizontal'' subpopulation of \cite{Guttman2026Subpops}. At larger mass ratios of $q \simeq 1$, mass-ratio-reversed stable mass transfer and tidal spin-up of the second-born BH may play a significant role \cite{Qin2018Spin,Bavera2020SpinOrigin,Zevin2022SuspiciousSiblings,Broekgaarden2022MRR,Chen2026SMTqRelation}. This matches the broadening of the spin distribution that we and others find (e.g., see \cite{Flanagan2026TransitionsInQandChieff, GWTC6Population}) for larger mass ratios. Chemically homogeneous evolution at the upper mass end {could contribute to} the broader, positively skewed spins \cite{deMink2009RotationalMixing,Mandel2016CHE}.

Hierarchical (2G+2G and 2G+1G) mergers could also contribute to the Intermediate Mass group and the corresponding chirp-mass region. Refs. \cite{Tiwari2021,Tiwari2023,Tiwari2026} model the mass spectrum with a hierarchical merger ladder and find a peak in the chirp-mass spectrum consistent with the Intermediate Mass group. {Consistent with this, \cite{Ye2026ClusterChannel} find that for systems with $20 \ \ms < m_1 < 50 \ \ms$, the total merger rate could consist of up to 40\% second-generation mergers.}

\subsubsection{The High Mass Groups}
The High Mass group could be interpreted as a mixture of at least two formation channels. It contains the $m_1 \sim 30$--$35\ \ms$ feature. {Population studies of GWTC-5.0 found this feature to be more consistent with a slope break than a true peak \cite{GWTC5Population}, while with GWTC-6.0, the evidence for a peak has increased again, particularly for $m_2$ \cite{GWTC6Population}. It is clear that the BBHs in this region} favor near-equal masses and symmetrically distributed spins centered about zero \cite{GWTC5Population, GWTC6Population}. Systems in and around this mass feature could originate from first-generation dynamical BBH mergers in globular clusters{, that form with very low metallicity and thus have preferentially higher masses}. This channel produces low, isotropically oriented spins near $q \simeq 1$ \cite{Antonini2023GCPeak, Flanagan2026TransitionsInQandChieff}, yet its origin remains debated \cite{GWTC5Population, KishoreRoy2025Crisis}. The heavy primary mass tail, whose 95th percentile lies at $m_1 \simeq 84\ \ms$, most naturally requires a dynamical and/or hierarchical component \cite{GWTC5Population, PISN-GAP_Antonini, MaganaHernandez:2025fkm, Flanagan2026TransitionsInQandChieff}. In this scenario, 2G+1G mergers would pair $m_1 \sim 70 \ \ms$ remnants with $m_2 \sim 35 \ \ms$ companions in dense star clusters \cite{70Mass_Bump_IMHAP,Ginat2026Peak70}. These masses are above the PISN cutoff, whose lower edge is still under debate \cite{Ray2026_NoPISN_GAP}, but likely in the region of $40$--$60 \ \ms$ \cite{Farmer2019MindTheGap,Hendriks2023PPISNnot35Peak,Tong2026MassGap,PISN-GAP_Antonini}. In addition to star clusters, a significant contribution to the High Mass group could come from hierarchical mergers in active galactic nuclei (AGN) disks. These mergers would likely populate the upper mass gap while imparting a modest positive spin asymmetry \cite{McKernan2018AGNBBH, Tagawa2020AGNSpins, McKernan2022AGNqchieff}. Consistent with a PISN edge in first-generation BBH mergers, the secondary masses stack up mostly below the lower edge of the pair-instability mass gap at $m_2 \sim 30^{+23}_{-13} \ \ms$. This echoes findings that the gap may only be found in the secondary-mass spectrum \cite{PISN-GAP_Antonini,MaganaHernandez:2025fkm,Tong2026MassGap, GWTC6Population}.

As expected for dynamical assembly, the spin distribution of the pooled posterior samples is broad and symmetric about zero. This is also reflected by the hierarchical inference results, which for the corresponding high chirp-mass region $\mathcal{R}_4$ give a near-zero median with a slight positive asymmetry. Together with the distribution of mass-ratios peaking around $q {\sim} 0.9$, these results are consistent with the bulk of the high chirp-mass region ($\mathcal{R}_4$) being dominated by the $m_1 \sim 35 \ms$ feature of BBHs with similar masses ($q \approx 1$) and a lower-$q$ hierarchical tail.

\subsubsection{Outlier Groups/Events}
UMAP and HDBSCAN also consistently separate three additional single-event groups from the overall population. GW231123 (Extreme High Mass) is the most massive BBH merger to date (within or above the suggested PISN mass gap), with both component masses mostly beyond $100\ \ms$, near-equal masses ($q=0.86_{-0.14}^{+0.12}$), and large spin magnitudes of $a_1 = 0.90^{+0.10}_{-0.19}$ and $a_2 = 0.91^{+0.09}_{-0.22}$. These properties point towards a hierarchical merger and dynamical assembly in dense stellar environments \cite{Gerosa2021Hierarchical,Abac2025GW231123}. GW241011 (Low $q$, High $\chi_{\mathrm{eff}}$ group) has a very well-constrained, high effective inspiral spin of $\chieff = 0.51^{+0.06}_{-0.05}$. {The spins are aligned and at least the primary spin magnitude is large. Thus, GW241011 is} most naturally interpreted as a hierarchical merger \cite{GW241011_and_GW241110_Paper,He2026DynamicalOriginGW241110GW241011}. {However, due to its low mass ratio of $q = 0.31^{+0.08}_{-0.07}$, mass-ratio reversal in a common-envelope phase has also been suggested as an alternative formation channel \cite{Hu2026GW241011}}. In contrast to GW241011, GW241110 has an anti-aligned primary spin ($\chieff = -0.41^{+0.20}_{-0.23}$) and nearly exclusively populates the Low Mass, Low $\chi_{\mathrm{eff}}$ group. Its mass-ratio distribution is broad ($q = 0.61^{+0.30}_{-0.25}$). Its negative effective inspiral spin still suggests a hierarchical origin \cite{GW241011_and_GW241110_Paper,He2026DynamicalOriginGW241110GW241011}. As these three events lead the UMAP-independent outlier ranking in Section \ref{subsubsec:outlierranking}, they likely represent the extreme tails of the spin and mass distributions, most consistent with hierarchical or dynamical assembly. GW240925, which populates the Low Mass Bridge, is a high-$q$, low-$z$ event bridging the Extreme Low Mass and Low Mass groups and is not interpreted separately.

\subsubsection{From Field Binaries to Dynamical Systems Along the Chirp Mass}

{In our hierarchical inference, the distribution of the effective inspiral spin evolves non-monotonically alongside increasing mass. The $\chieff$ distribution is narrow and positively offset for the lowest chirp-mass regions, becomes broadest and most symmetric in the intermediate chirp-mass region, and shifts closest to zero mean for the high chirp-mass region (see Figure \ref{fig:chieffmarginal} and Table \ref{tab:HBIResults} for full details).} The widening and narrowing of the distribution of $\chieff$ is in agreement with the results in Refs. \cite{GWTC5Population, GWTC6Population}, where alternating tight and broad spin distributions are found for similar primary-mass regions. This also indicates that the non-monotonicity is not just a modeling artifact. Taken together, the spin evolution suggests a transition from primarily isolated field binaries at low masses toward dynamical and hierarchical binary formation at higher masses. {The intermediate chirp-mass region presents a subpopulation exception, likely reflecting a mixture of overlapping channels such as spun-up (or chemically homogeneous) isolated binaries with dynamical or hierarchical mergers.} This evolution is also not monotonic event by event. Outliers, such as GW241011 ($\chieff = 0.51^{+0.06}_{-0.05}$) and GW241110 ($\chieff = -0.41^{+0.20}_{-0.23}$) in the low chirp-mass regime, and GW231123 ($\chieff = 0.31^{+0.32}_{-0.49}$) at the extreme masses, demonstrate that dynamical or hierarchical mergers may occur across the entire mass spectrum.

\subsection{Mass-Ratio--Effective-Spin Correlation} \label{subsec:qchieff_discussion}

The hierarchical inference results suggest a positive correlation of the mean effective inspiral spin parameter $\mu_\chi(q)$ with $q$ for the low chirp-mass region. No evolution of $\mu_\chi(q)$ is inferred in the intermediate chirp-mass region, but a negative correlation is preferred in the high chirp-mass region. This inverts the trend seen in the unweighted posterior density plots of Figure \ref{fig:qchieff}. In the Bayesian inference, the 90\% credible intervals of $\mathcal{R}_2$ (low chirp mass) and $\mathcal{R}_4$ (high chirp mass) in $\mu_\chi$ separate entirely for $q \lesssim 0.6$ and $q \gtrsim 0.9$. The global fit lies squarely between them and remains consistent with no evolution, in agreement with results of \cite{GWTC5Population}. This shows that a single fit for the entire population can obscure opposing mass-dependent trends. Furthermore, the previous UMAP GWTC-3 analysis found an anti-correlation for both the posterior samples \emph{and} the hierarchical inference results \cite{Amsellem2026UMAP}. With GWTC-3 data and the population models then in use, several other works also found such an anti-correlation (see, e.g., \cite{Callister2021qchieff,Adamcewicz2022UnequalMassLargerChieff,Adamcewicz2023qchieff,GWTC3Population,KishoreRoy2025Crisis}). With GWTC-4.0, Ref. \cite{GWTC4Population} still finds evidence for a correlation, but cannot tell whether the mean or the width of the $\chieff$ distribution drives it. With GWTC-5.0, Ref. \cite{GWTC5Population} finds no evolution of the mean ($\delta\mu_{\chieff|q} = -0.03^{+0.15}_{-0.15}$) and a width that grows toward unequal masses, which has been confirmed in the latest GWTC-6.0 population analysis \cite{GWTC6Population}. Our global fit agrees with this. Splitting by primary mass instead of chirp mass, Ref. \cite{Sridhar2026Peak} finds no significant correlation in any of three ranges with GWTC-4.0 data.

In addition to the growth of the catalog, the fiducial primary-mass model has changed: GWTC-3 analyses frequently adopted a \textsc{Power Law + Peak} (\textsc{PL+P}) model, not flexible enough to capture a break in the power law and multiple peaks in the mass spectrum. When swapping our primary-mass model from \textsc{BPL+2P} to \textsc{PL+P}, we find that the GWTC-3 model removes the positive correlation in the low chirp-mass region. We therefore suggest that the change in correlation trends from GWTC-3 to GWTC-5.0 is driven both by the GW data from the new detections and by the choice of modeling. Note that applying the updated GWTC-5.0 \textsc{BPL+2P} primary-mass model to the GWTC-3 data, we find that this largely recovers the same trends as in our fiducial GWTC-5.0 data and \textsc{BPL+2P} analysis.

In contrast to the mean, the width of the $\chieff$ distribution, $\log_{10}\sigma_\chi(q)$, is strongly anti-correlated with $q$ in the low chirp-mass region ($\mathcal{R}_2$), high chirp-mass region ($\mathcal{R}_4$) and the global fit (as in \cite{GWTC5Population,GWTC6Population}). The Three Transitions model of \cite{GWTC5Population} shows that a broad, uniform effective inspiral spin population resides in two primary-mass regions: between $\simeq 13-20 \ \ms$ and for $m_1 > \tilde{m}_\mathrm{high} \simeq 42 \ \ms$. The primary-mass regions in between ${\sim}20$--$42 \ \ms$ and below ${\sim} 13 \ \ms$ are found to contain a narrow $\chieff$ distribution. This appears consistent with our findings from Fig. \ref{fig:qchieff_hbi} as we explain in what follows. At fixed chirp mass, $m_1$ increases as $q$ decreases ($m_1 \propto \chpm\, q^{-3/5}(1+q)^{1/5}$). For a binary with $\chpm=8.4 \ \ms$ ($31 \ \ms$) in the low chirp-mass region (high chirp-mass region), decreasing $q$ from near unity to $0.5$ moves $m_1$ from $\simeq 9.6$ to $14 \ \ms$ (from $\simeq 36$ to $51 \ \ms$), i.e., from a narrow into a broad effective inspiral spin band of \cite{GWTC5Population}. This yields a negative correlation of $\log_{10} \sigma_\chi(q)$ with $q$ in those regions. By contrast, decreasing $q$ in the intermediate chirp-mass region ($\chpm \sim 15.2 \ \ms$ and $m_1 \simeq 17.5 \to 25 \ \ms$) leads to $m_1$ being moved from the broad into the narrow $\chieff$ region, consistent with a tightening of $\chieff$ at low $q$. {The newer GWTC-6.0 population analysis further strengthens this result, as its transition masses are at ${\sim} 11.3 \ \ms$, ${\sim} 21.7 \ \ms$ and ${\sim} 40.5 \ \ms$ alongside parallel variations in $q$ \cite{GWTC6Population}.}

The evolution of the $\chieff$-width suggests that a mixture of subpopulations contributes to the individual chirp-mass regions. The narrow spin distribution of the low chirp-mass region around $q \simeq 1$ is anchored by the $m_1 \sim 10 \ \ms$ isolated-binary peak. This formation channel usually does not generate strong $q$--$\chieff$ anti-correlations without spin-up assumptions \cite{Broekgaarden2022MRR,Zevin2022SuspiciousSiblings}. However, the low-$q$ broadening within the low chirp-mass region ($\mathcal{R}_2$) is strongly driven by only three events discussed above: excluding GW240925, GW241011, and GW241110 significantly flattens the width slope $\beta_\chi$, while the correlation of the mean effective inspiral spin and $q$ remains positive. {Meanwhile, Refs. \cite{GWTC5Population, GWTC6Population} finds that omitting GW241011 and GW241110 does not significantly affect the $\chieff$-width broadening for the \emph{global} population, which we recover as well.} Asymmetric hierarchical mergers offer a natural explanation for the low-$q$ broadening \cite{GWTC5Population,Tong2025Subpop,Plunkett2026Hierarchical,GWTC6Population}, because these systems obtain $a_1 \sim 0.7$ and acquire randomized dynamical tilts \cite{Fishbach2017SpinMagnitude,Gerosa2021Hierarchical,Vijaykumar2026SpinMagnitude}. 

Similarly, the high chirp-mass region's negative slope may be explained by a mixture of systems from the $m_1 \sim 35 \ \ms$ 1G feature near $q \simeq 1$ with tight spins, combined with broader spin systems at higher masses. Both $70+35~\ms$ 2G+1G hierarchical mergers at lower $q$ \cite{Gerosa2021Hierarchical,70Mass_Bump_IMHAP,Ginat2026Peak70} and AGN formation channels produce broader spins and a negative slope of $\mu_\chi(q)$ toward unequal masses \cite{Tagawa2020AGNSpins,McKernan2022AGNqchieff}.

\subsection{Methodological Caveats and Limitations} \label{subsec:caveats}

The main limitation of this work remains that the clustering is based on GW posterior distributions only. We therefore view the UMAP/HDBSCAN-identified groups {as data-driven structural hypotheses, rather than rigorously inferred subpopulations.} However, we have made significant efforts to {assess the stability of these findings}. We find that the identified groups are, given the current data and our outlined methodology, robust and reproducible.

{Selection effects persist after our sample-level reweighting in UMAP, because sub-threshold mergers remain absent from the catalog. The embeddings thus only reflect the detected source-frame population and not a full astrophysical rate of BBH mergers. The structure identified by UMAP and HDBSCAN is only mildly dependent on the input parameterization (see Appendix~\ref{subsec:inputs_consistent}): the major groups remain consistent for other input parameter combinations in 2D and 3D embeddings.}

{While our hierarchical inference accounts for selection effects via search injections, it relies on hard chirp-mass cuts and on fixing the stage-1 population parameters for the subsequent stage-2 fit. These choices can have a significant impact on the inference results. When using the maximum-likelihood stage-1 population parameters, the widths of mass-spectrum peaks significantly shrink, and the low-mass taper moves to higher masses. This results in a near-exponential rise of the marginalized $p(q)$ distribution for the extreme low chirp-mass region and also affects the ``All BBH'' sample, because the contribution of the low-mass systems is still significant. Larger catalogs will eventually permit full joint modeling within subpopulations.}

\section{Conclusion} \label{sec:conclusion}

We have presented a data-driven, model-agnostic population analysis of the binary black hole catalog GWTC-5.0 using UMAP and HDBSCAN. We tested the optimized embedding and clustering extensively for robustness. {Additionally, we independently validated group membership and ranked outlier gravitational-wave events. We further} supplemented the astrophysical interpretation with results from a more traditional Bayesian inference framework, applied to the individual BBH groups.

Our main results are:
\begin{itemize}
    \item \textit{Three large (chirp-) mass groups:} UMAP and HDBSCAN cluster the bulk of the BBH mergers into a Low Mass, Intermediate Mass and High Mass group. The overall highly stable Low Mass and High Mass groups map cleanly onto the well-established $10 \ \ms$ peak and ${\sim} 35 \ \ms$ feature (plus high-mass tail) \cite{GWTC5Population,Flanagan2026TransitionsInQandChieff}. The Intermediate Mass group is a more tentative finding.
    \item \textit{Tentative but stable Extreme Low Mass group}: Four events consistently form a group below the low-mass peak in both chirp and component masses. Their spins and masses are consistent with partial fallback 1G+1G isolated binaries \cite{Fryer2012,Schneider2020,Schneider2023}.
    \item \textit{Outlier events:} GW231123, GW241011, and GW241110 form single-event groups in our UMAP/HDBSCAN-based partitioning. Our energy-distance-based outlier ranking independently verifies this finding, pointing toward distinct formation channels including dynamical assembly or hierarchical mergers.
    \item \textit{Hierarchical inference trends of mass ratio and effective inspiral spin}: posterior samples of low-mass events show an anti-correlation between $\chieff$ and $q$. Our inference results suggest an inversion of this trend: low chirp-mass regions favor a positive correlation of $\mu_\chi(q)$ with $q$, while high masses favor a negative correlation of $\mu_\chi(q)$. Testing \textsc{PowerLaw+Peak} and \textsc{BrokenPowerLaw+2Peak} models across GWTC-3 and GWTC-5.0 data shows that the previously reported anti-correlation in the GWTC-3 low chirp-mass region is likely driven by both the data and the more flexible primary-mass model (a broken power law with peaks at $m \sim 10 \ \ms$ and $m \sim 35 \ \ms$); with \textsc{PowerLaw+Peak}, the GWTC-5.0 low-mass slope is consistent with zero. Meanwhile, $\log_{10}\sigma_\chi(q)$ exhibits an anti-correlation for both low- and high-mass regions, whereas the intermediate-mass region has the broadest $p(q)$ and $p(\chieff)$ with low-$q$ spin tightening. This supports the finding that there are different effective spin distributions across primary masses, where hierarchical mergers play a role in the broadening at low mass ratios for the low and high mass regions.
\end{itemize}

Compared to the previous GWTC-3 analysis \cite{Amsellem2026UMAP}, we generally find good agreement. GW190521 is no longer the most prominent outlier in the larger GWTC-5.0 sample, but it still lies at an edge of the High Mass group. Our outlier analysis is also consistent with the previous outlier status in GWTC-3, because most higher-ranked events are from the newer GWTC releases. Some of the features depend on the hyperparameters and seeds: the Bridge group identified with GWTC-3 data sometimes appears as a diffuse feature between a potential Intermediate Mass group and the High Mass group. Lastly, we find that the newer data and updated primary-mass model invert the previously identified anti-correlation of the mean effective inspiral spin parameter in the low chirp-mass region. Other correlation trends are consistent.

We have shown that UMAP, combined with a clustering algorithm such as HDBSCAN, may be used to characterize GWTC-5.0 and motivate targeted hierarchical population analysis. The most tentative feature in our analysis, the Intermediate Mass group, may sharpen or merge with one of the other groups once additional, more precise GW data become available in future observations. {We therefore suggest similar data-driven analyses to examine GWTC-6.0 and later to inspect whether such a feature persists} \cite{GWTC6Overview}.

\begin{acknowledgments}

We thank Katie Breivik for useful discussion. AP is supported by NSF Grant No. 2308193 and by the National Aeronautics and Space Administration under Grant No. 22-LPS22-0025.

This research has made use of data or software obtained from the Gravitational Wave Open Science Center (gwosc.org), a service of the LIGO Scientific Collaboration, the Virgo Collaboration, and KAGRA. This material is based upon work supported by NSF's LIGO Laboratory which is a major facility fully funded by the National Science Foundation, as well as the Science and Technology Facilities Council (STFC) of the United Kingdom, the Max-Planck-Society (MPS), and the State of Niedersachsen/Germany for support of the construction of Advanced LIGO and construction and operation of the GEO600 detector. Additional support for Advanced LIGO was provided by the Australian Research Council. Virgo is funded, through the European Gravitational Observatory (EGO), by the French Centre National de Recherche Scientifique (CNRS), the Italian Istituto Nazionale di Fisica Nucleare (INFN) and the Dutch Nikhef, with contributions by institutions from Belgium, Germany, Greece, Hungary, Ireland, Japan, Monaco, Poland, Portugal, Spain. KAGRA is supported by Ministry of Education, Culture, Sports, Science and Technology (MEXT), Japan Society for the Promotion of Science (JSPS) in Japan; National Research Foundation (NRF) and Ministry of Science and ICT (MSIT) in Korea; Academia Sinica (AS) and National Science and Technology Council (NSTC) in Taiwan.

Large Language Models (Claude Fable 5, Opus 4.8, 5, 5.5, OpenAI's free version of ChatGPT and Gemini Neon) were used in the preparation of this work to assist with code writing and text review. Opus was used to generate parts of the code and its optimization. Gemini Neon was used to assist in re-ordering parts of the discussion and conclusion. All LLM outputs were verified, tested and validated by the authors.

The authors acknowledge the IT Support Team of the Faculty of Physics at LMU for maintaining and supporting the HPC, storage, and computational infrastructure used in this work. This research used resources provided by the Vera Cluster at the Pittsburgh Supercomputing Center (PSC).

\end{acknowledgments}

\clearpage\onecolumngrid\appendix

\section{Additional Verification of Fiducial Embedding} \label{sec:appendix_verification}

\subsection{Baseline Embeddings} \label{subsec:baseline}

\begin{figure*}[!t]
        \centering
        \includegraphics[width=0.48\textwidth]{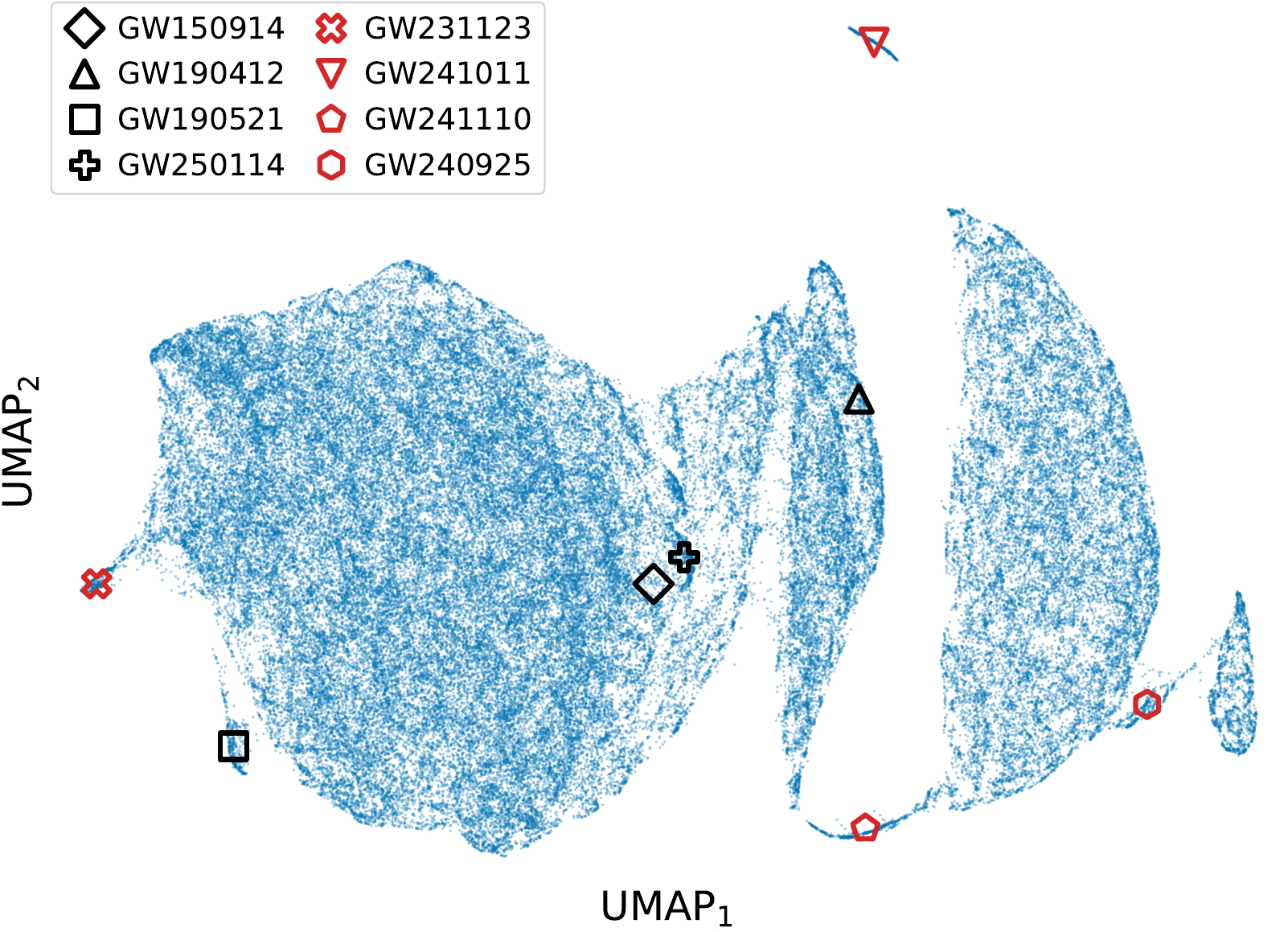}\includegraphics[width=0.48\textwidth]{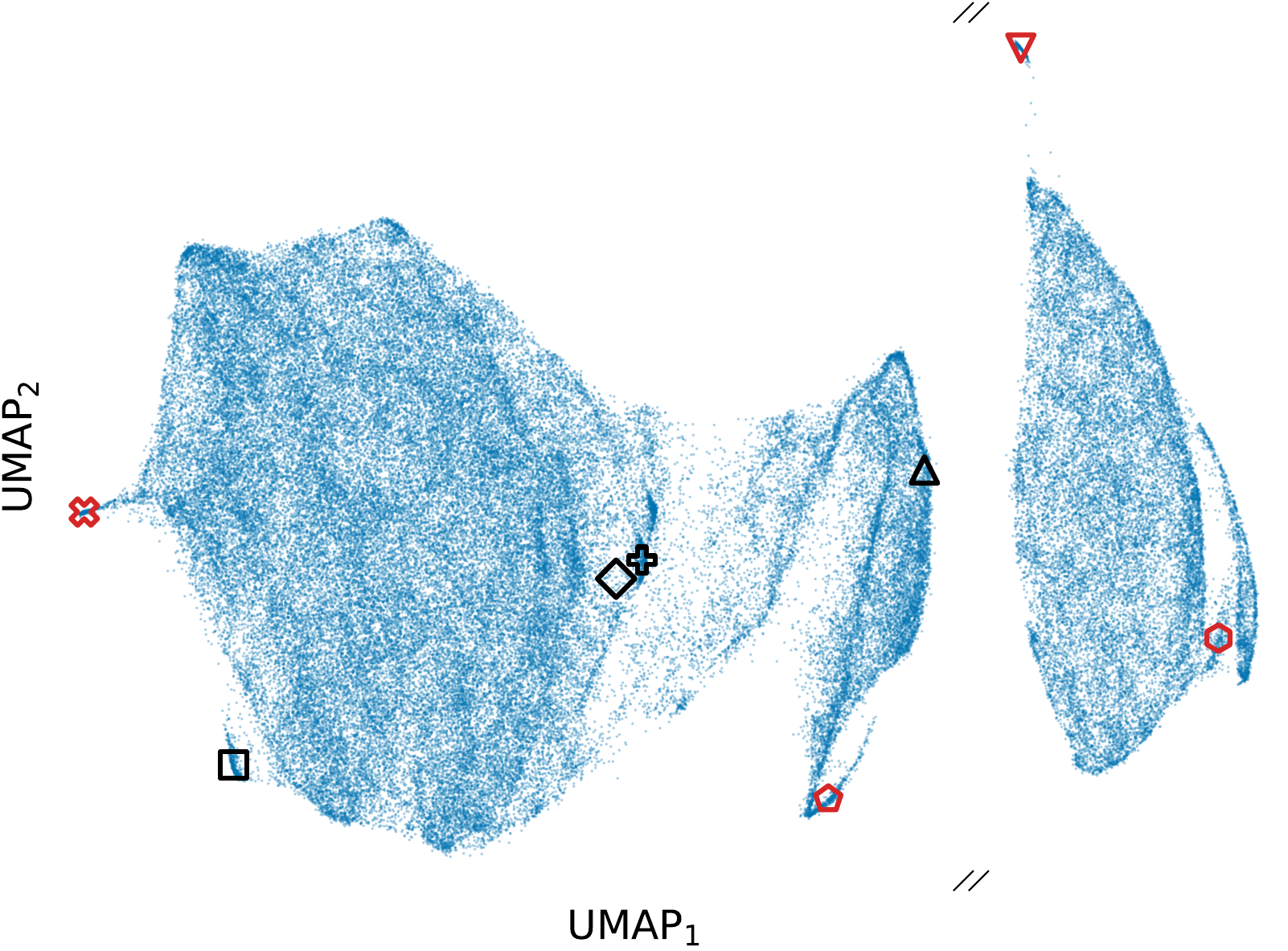}
    \caption{Low-dimensional representation of the GWTC-5.0 data using UMAP. We plot the ``baseline'' (default UMAP hyperparameters; left) and GWTC-3-like (UMAP hyperparameters from previous GWTC-3 analysis; right) embeddings with markers highlighting special events. Each event marker is placed at the median UMAP coordinates of that event's samples. Note that the x-axis is broken for the GWTC-3-like case. UMAP is able to distinguish between groups and embeds the samples, to some extent, in similar structures not only in these two GWTC-5.0 embeddings, but also when comparing to the previous fiducial embedding in GWTC-3 \cite{Amsellem2026UMAP}.}
    \label{fig:embeddings_baseline}
\end{figure*}

To establish a baseline and allow direct comparisons to our previous work, we run UMAP (without hyperparameter optimization) for the default hyperparameters set by the UMAP developers and with the identical hyperparameters from our GWTC-3 analysis \cite{Amsellem2026UMAP}. We show these baseline embeddings in Figure \ref{fig:embeddings_baseline}. We find two major groups, with some diffuse structure in between. In addition, we find multiple very small clusters corresponding to samples from just one event in both cases.

We see a well-separated group to the right, shaped roughly like a half-moon, that we can identify as the ``Low Mass'' group. In the default case, {a small satellite group separates from the Low Mass group, but is connected via a branch of samples in between. An additional larger group appears further away to the left, with another bridge-like connection. One cluster of samples is found quite distant from both major groups at the top}. For the GWTC-3-like embedding, the groups {to the right of the Low Mass cluster} are less cleanly separated but are still visually disjoint from the main Low Mass cluster. The large group on the left resembles a bird with a long beak for both embeddings. The necks of the birds may be associated with the Bridge group (between the intermediate and the High Mass group) found in the previous GWTC-3 analysis, but are more diffuse. Lastly, what could be seen as the birds' feet are partially separate clusters. For both cases, most of the indicated events are located at particular places in the embedding spaces: GW231123 marks the most massive binary black hole merger confidently detected to date and sits at the edge of both embeddings; GW190521 is another high-mass merger occupying a nearly disjoint separate group in both cases. In the previous GWTC-3 analysis, it was found to mostly occupy an entirely separated cluster, indicative of its generally special and debated status among the BBH population \cite{GWTC2_Population,Essick2022CoarseGrainedLikelihoods}. The fact that it again separates to some extent, even for a much larger sample of BBH, signifies its peculiarity.  In both embeddings, GW241011 is strongly separated from the major groups, while GW241110 is more closely attached to the main group, although still in a distinct position. GW241110 and GW241011 are estimated to have low ($\chi_\mathrm{eff} = -0.41_{-0.23}^{+0.20}$) and high effective inspiral spins ($\chi_\mathrm{eff} = 0.51_{-0.05}^{+0.06}$), respectively. {Also in both embeddings, the peculiar low-mass-ratio event GW190412 resides at the edge of the birds' head. GW250114, the highest signal-to-noise ratio (SNR) event detected to date, is part of the main cluster, but sits at the edge between the somewhat diffuse bridge-like feature and the main cluster. It also sits close to the first GW detection, GW150914, signifying the similarity of those two events.}

\subsection{Reweighting Influence on Structure} \label{subsec:Reweighting}

Previously, we outlined our sample reweighting procedure to incorporate selection effects and undo the prior from PE. When omitting the selection effects reweighting, we obtain structurally nearly identical embeddings after the hyperparameter optimization. {We find the same features and groups as with the selection reweighting, although the Intermediate Mass group appears slightly more frequently. When additionally omitting the prior removal, we still} find qualitatively similar embeddings containing three (sometimes four) major groups, identifiable as Low Mass, Intermediate Mass and High Mass groups. When finding four major groups, the Intermediate Mass group is split in two. {While most single-event groups are formed by the same events as in the fiducial case, there is a larger variability in both the number and distinct events that form these}. From these reweighting tests we conclude that the prior has a more significant influence on the UMAP embeddings than the selection function. Independent of which reweighting procedure is used, we find consistent large and small features. This suggests that the identified features and trends are largely inherent to the data and neither a PE artifact nor UMAP- or HDBSCAN-induced structure.

\subsection{Sensitivity of the Results to the UMAP Input Space} \label{subsec:inputs_consistent}

We motivated why we chose $m_1$, $m_2$, $z$ and $\chieff$ as UMAP inputs for our fiducial results in Section \ref{subsec:GWTC}. {Here, we test whether the groups} uncovered by UMAP and HDBSCAN are universal across different inputs.

\subsubsection{Mass Parameters} \label{subsubsec:mcq}

We perform a reduced hyperparameter optimization after replacing the inputs $m_1$ and $m_2$ with $\chpm$ and $q$. We obtain the ``best'' embedding in the same way as outlined in Appendix \ref{subsec:choosingfiducial}. {The embeddings for the optimal hyperparameters are very stable, but} we only find embeddings with four or five groups. Their major structures are virtually identical to the fiducial result with three large groups (Low Mass, Intermediate Mass and High Mass groups) as well as a few single-event groups. We again find GW231123 and GW241011 to be the most consistent single-event groups. The Intermediate Mass group is now more consistent, as it appears in all 48 embeddings. This suggests the Intermediate Mass group reflects structure in chirp mass, but whether HDBSCAN resolves it as a separate cluster depends on the mass parameterization.

\subsubsection{(Generalized) Precessing Spin Parameter} \label{subsubsec:AddingChiP}

We also use the precessing ($\chi_\mathrm{p}$) and generalized precessing ($\chipgen$) spin parameters as UMAP inputs \cite{Gerosa2021chipgen}. They are defined as
\begin{align}
    \chi_\mathrm{p} = \max \left(a_1\sin\tau_1, \tilde{\Omega}a_2\sin\tau_2\right), \quad \tilde{\Omega} = q\frac{4q+3}{3q+4},
\end{align}
and
\begin{align}
    \chipgen = \sqrt{(a_1\sin\tau_1)^2 + (\tilde{\Omega}a_2\sin\tau_2)^2 + 2\tilde{\Omega} a_1 a_2 \sin\tau_1 \sin\tau_2 \cos\Delta\phi}, \quad \Delta\phi = \phi_2 - \phi_1.
\end{align}

When the (generalized) precessing spin parameter $\chipgen$ or $\chi_\mathrm{p}$ is added to the UMAP input space, the embeddings do not form detached groups. Instead, connected overdensities form, which HDBSCAN identifies as groups. The resulting groups again resemble the structure seen previously, with the same variability in their features. Specifically, Low Mass and High Mass groups are always present, an Intermediate Mass group usually appears, and a few single-event groups emerge. We note that the highest SNR event GW250114, identified as having a high outlier score in Section \ref{subsubsec:outlierranking}, now often forms one of the single-event groups. This is not surprising given its very low and well-constrained precessing spin $\chipgen = 0.10^{+0.19}_{-0.08}$ (median and 90\% CI).

With all of the consistency tests, we conclude that the identified features are mostly inherent to the data and not induced by UMAP or HDBSCAN. This particularly holds for the Low Mass and High Mass groups.

\subsection{Embedding Comparisons}\label{subsec:embedding_comparison}

\begin{figure}[tbp]
    \centering
    \includegraphics[width=\textwidth]{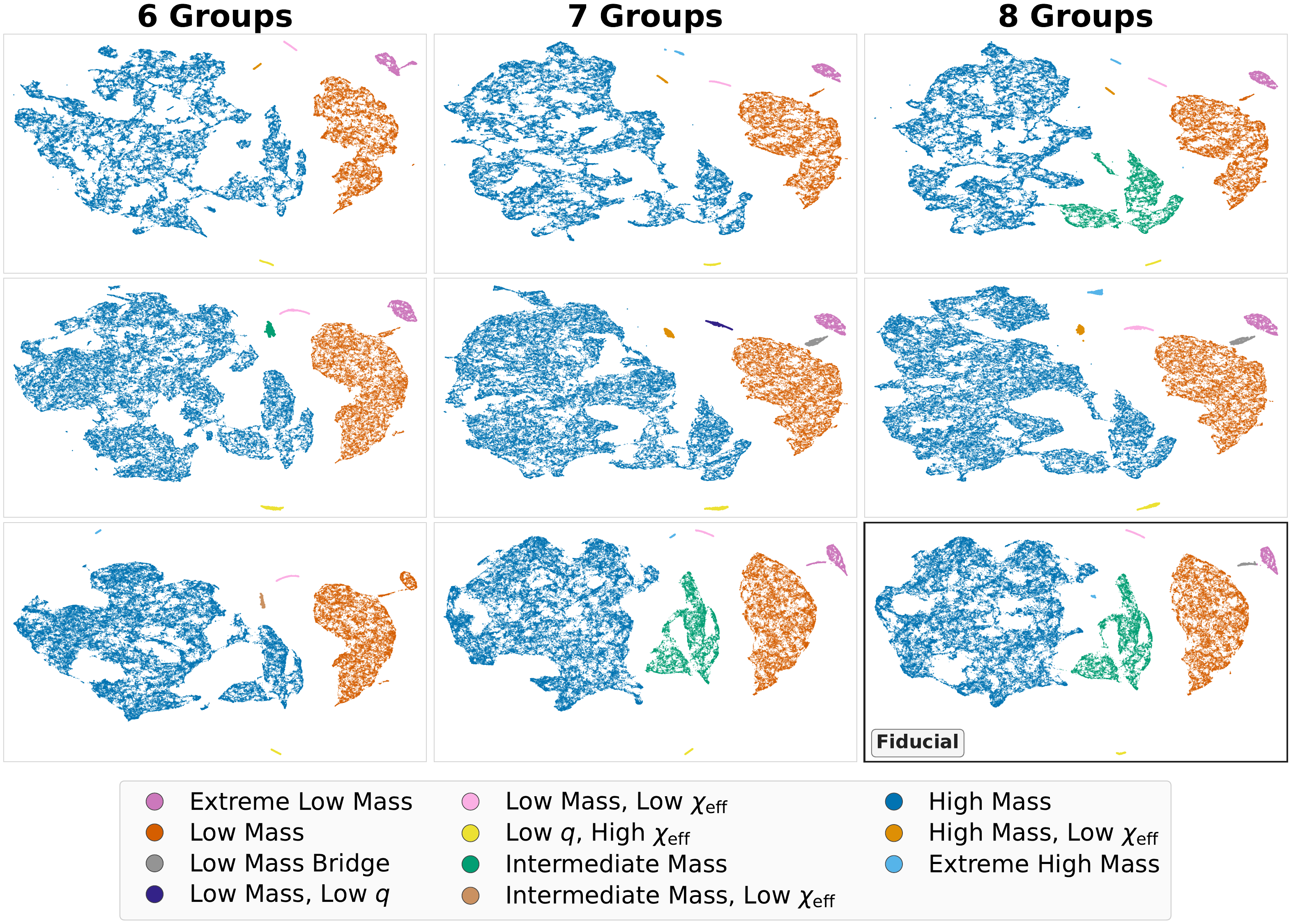}
    \caption{Nine representative low-dimensional representations of the GWTC-5.0 BBH data. All displayed embeddings are obtained for the same optimized UMAP + HDBSCAN hyperparameters. From left to right, each column contains embeddings with six to eight groups per embedding. The bottom right embedding is our fiducial result.}
    \label{fig:6to8groups}
\end{figure}

We have outlined how to choose a fiducial embedding in a data-driven way in Appendix \ref{subsec:choosingfiducial} and characterized our fiducial result in Section \ref{subsubec:res_fiducial}. Nevertheless, we illustrate how the groups change for different UMAP and data sampling seeds and how individual samples spread differently in those cases below. We show nine representative embeddings with six, seven, or eight groups. For each different number of groups, we display three embeddings in Figure \ref{fig:6to8groups}. The bottom right subplot displays the fiducial embedding.

Although the number of identified groups changes, the overall structure of the embeddings is very similar. Even when HDBSCAN does not identify the Intermediate Mass group, it is relatively clear where one would place it. Apart from this Intermediate Mass group effect, changes include either the merger of the Low Mass group with one of its satellites (e.g., top center, top right, bottom left) or the appearance of different single-event groups. One example includes GW190521, which forms a single-event group in the top right embedding (High Mass, Low $\chieff$).

\begin{figure}[tbp]
    \centering
    \includegraphics[width=\textwidth]{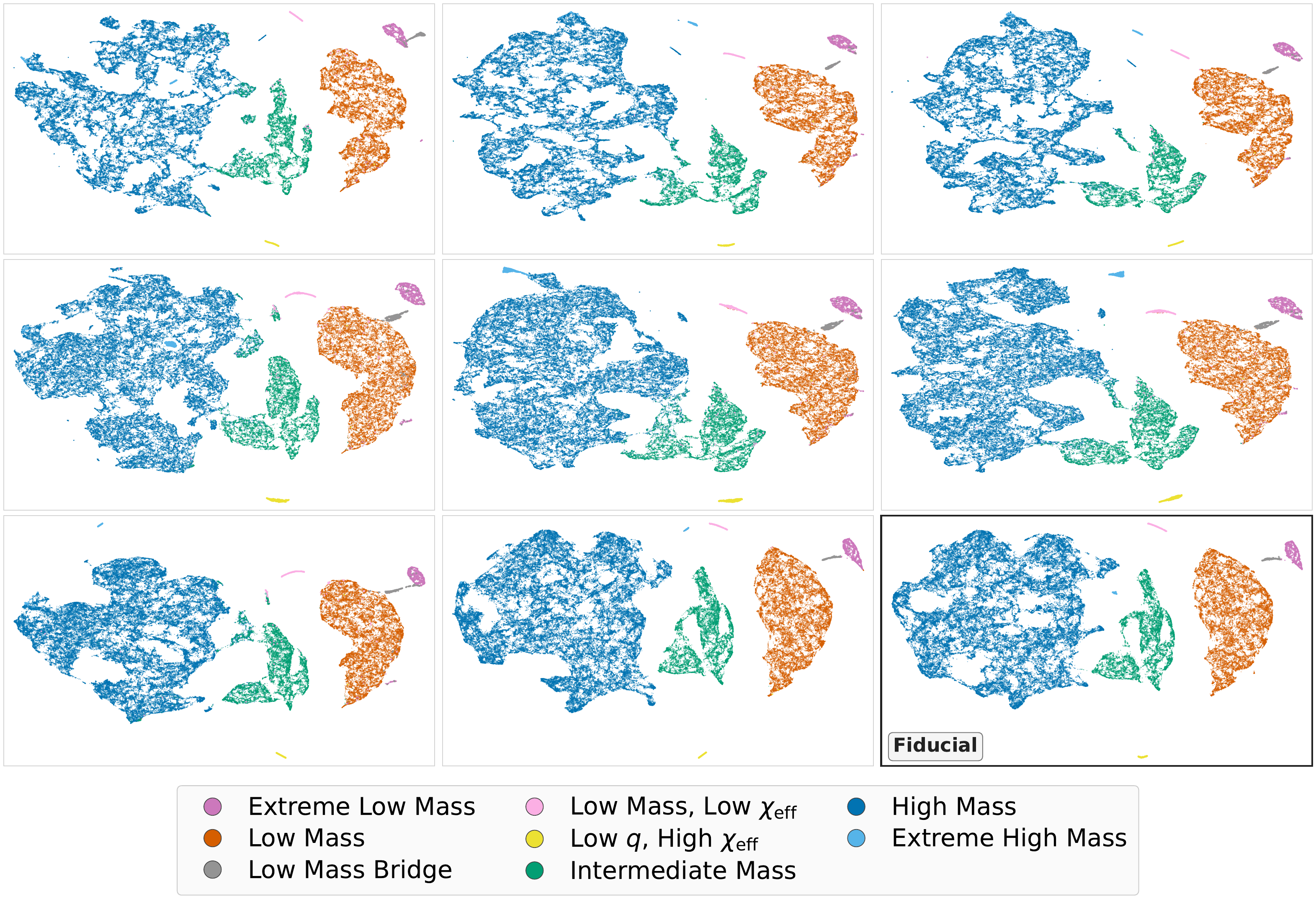}
    \caption{The same nine representative low-dimensional representations of the GWTC-5.0 BBH data as in Figure \ref{fig:6to8groups}. Group assignment (represented by color) is now taken from the fiducial embedding (bottom right) and mapped onto the other embeddings for each sample.}
    \label{fig:6to8groups_ref}
\end{figure}

In addition, it is interesting to see how samples from the fiducial embedding may be mapped onto other embeddings. We therefore repeat the plot but now color the samples with the groups assigned from our fiducial result. We show this in Figure \ref{fig:6to8groups_ref}.
Samples in the fiducial embedding map in an expected way onto the other embeddings. Most prominently, the Intermediate Mass group appears in a similar location across all embeddings. Also, the Extreme Low Mass group is remarkably consistent across embeddings, with little bleed of samples into other low-mass groups. The Extreme High Mass group, i.e., GW231123, does scatter into the High Mass group occasionally or relocate to edges of the High Mass group.

Overall, the comparison of different embeddings for the same optimized UMAP + HDBSCAN hyperparameters shows that the features in the fiducial embedding are consistent and not unique to a single embedding. During our analysis, we have compared many more embeddings, which support our findings here.

\section{3D Embeddings}\label{appendix:3DEmbeddings}

\subsection{Comparison to the Fiducial Result} \label{subsubsec:3DCompToFiducial}

We also experimented with 3D embeddings, with the idea that UMAP may be able to retain more structure than when compressing to 2D. To establish a comparison, we ran the exact same configuration as in the fiducial case and only changed the \verb|n_components| hyperparameter to 3. The resulting embedding is structurally very similar to what we find in the 2D case. The two main differences are: GW231123 does not occupy a separate single-event group and the somewhat fragile Intermediate Mass group is split in two. Concretely, this means that the lower left portion of the Intermediate Mass group in Figure \ref{fig:embedding_fiducial} breaks off. The Extreme Low Mass, Low Mass Bridge and Low Mass groups are virtually identical. They contain the same majority of samples for each event, with a low sample spread similar to that before. The High Mass group is also quite consistent with the fiducial result (168 out of 171 events are the same).

\subsection{\texorpdfstring{Addition of $\chipgen$ to 3D Embeddings}{Addition of chipgen to 3D Embeddings}}\label{subsubsec:3DAddingChiPGen}

In Appendix \ref{subsubsec:AddingChiP}, we tested the embedding output when adding the generalized precessing spin parameter as input to UMAP. Although features were identified in that case, it happened at the cost of ``carving out'' structure in the 2D space due to the large uncertainties in $\chi_\mathrm{p}$. We repeat this for the 3D embedding in the hope of being able to recover better separated clusters, given the lower compression required for UMAP. We thus run another optimization run with the previously identified best score parameters of $k=8$ and $\lambda_\mathrm{ECC} = 1$.

Indeed, the best hyperparameters produce a well-separated 3D output for all 48 embeddings. A visual inspection of all 48 embeddings shows consistent features with the 2D fiducial result. The majority of embeddings contain 5--6 groups, comprising three large groups and a few single-event groups. Choosing one embedding as a representative result with the same data-driven procedure as in Appendix \ref{subsec:choosingfiducial}, we obtain a 5-group 3D embedding. The two outlier groups primarily contain samples from GW231123 and GW241011. These are again consistent with the outlier ranking in Section \ref{subsubsec:outlierranking}. The Extreme Low Mass, Low Mass Bridge (GW240925), and Low Mass, Low $\chieff$ (GW241110) groups disappear. The first two are absorbed into the Low Mass group, while GW241110 samples relocate into the Intermediate Mass group. In the case of GW241110 it seems that the addition of $\chipgen$ smears out the separation in the high-dimensional space, because its $\chipgen$ posterior largely follows the prior. This makes it more similar to other events compared to the earlier embedding optimizations without $\chipgen$. The same argument applies for GW240925 (Low Mass Bridge group). However, the Extreme Low Mass group has two events (GW190924 and GW230627) with a significantly different posterior compared to the prior. The posterior is shifted toward lower values of $\chipgen$ and is more peaked than the prior. Compared to other events in the low-mass regime, however, this holds for the majority of them.

\begin{figure}
    \centering
    \includegraphics[width=0.55\linewidth]{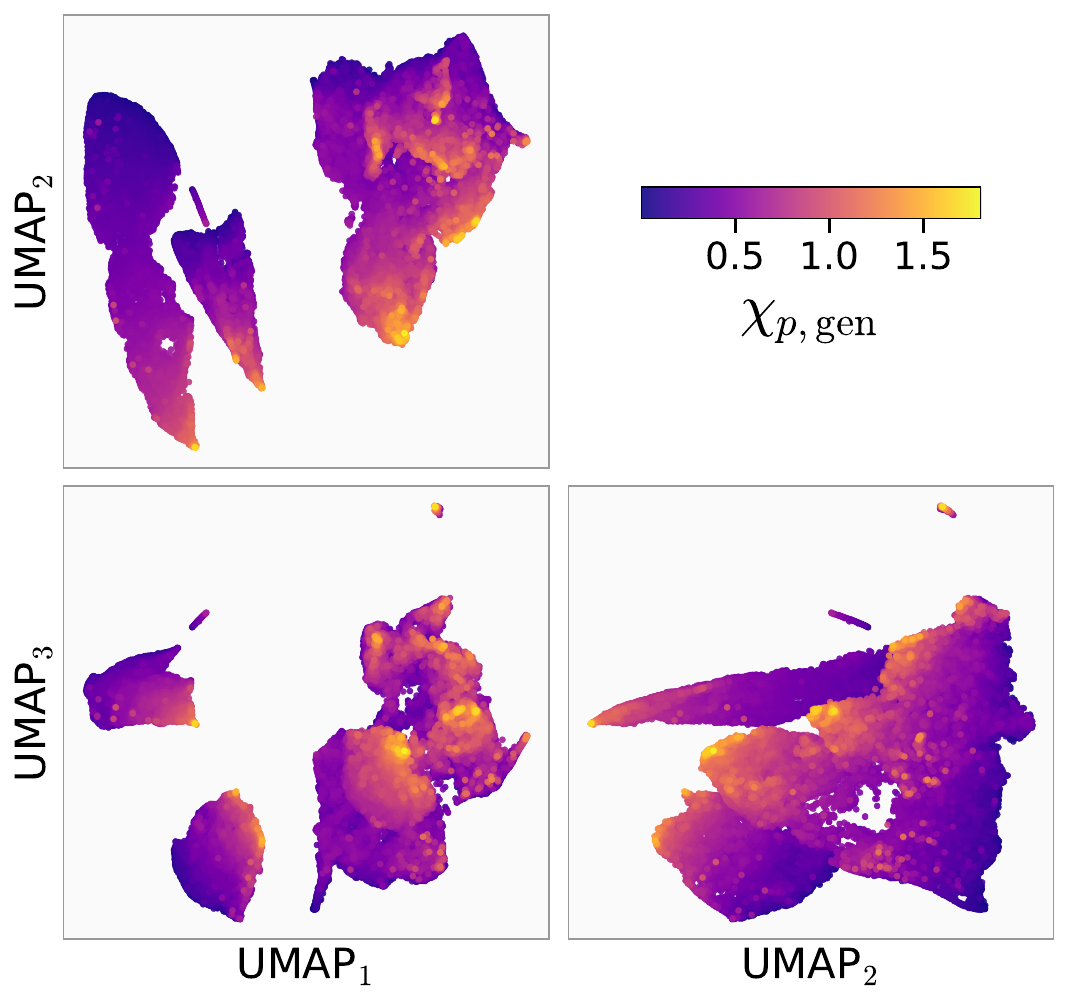}
    \caption{Visualization of the projected 3D embedding and color-coded $\chipgen$ values for each sample. Brighter colors indicate larger values of $\chipgen$.}
    \label{fig:3DChiPGen}
\end{figure}

We show the 3D embedding and color-code each sample according to its value of $\chipgen$ in Figure \ref{fig:3DChiPGen}. We recognize the similarity of the overall space as described, but also note the general homogeneous trend in $\chipgen$ across all groups. All groups exhibit a similar $\chipgen$-trend along the second UMAP axis. It seems that the evolution is so smooth that it does not provide enough information to separate additional groups. This is not unexpected given that its precision is limited.

We find qualitatively similar results when using the non-generalized precessing spin parameter $\chi_\mathrm{p}$, except that the group separation is somewhat weaker and we thus chose to show and discuss the results when using $\chipgen$.

When using a 3-dimensional output space in UMAP instead of 2D, UMAP, after the hyperparameter optimization, is able to separate clusters more clearly than in the 2D case. This suggests that a higher output dimensionality may improve the cluster finding for both precisely and poorly measured GW parameters.

\section{Hyperparameter Optimization and Fiducial Embedding Selection}
\label{sec:HypOpt}

This appendix specifies the optimization objective, hyperparameter search, and representative embedding selection used in the main analysis.

\subsection{Optimization Objective} \label{subsec:objective_score}

As shown above, the UMAP and HDBSCAN clustering analysis is seed- and hyperparameter-dependent. Manual exploration of seeds and hyperparameters is impractical given the large search space and may yield biased or unrepresentative results. To address this, we define an objective function that quantifies embedding quality and, together with an optimization algorithm, automatically identify optimal UMAP and HDBSCAN hyperparameters. The objective is to find hyperparameters that consistently maximize the score across different data-sampling and UMAP seeds, making the selection objective and reproducible. We specify the modeling choices of the objective function below and compare the explored configurations in Appendix  \ref{app:search_implementation}.

The two main requirements for the score are to obtain stable embeddings over seeds while uncovering structure in the GW data. We refer to more structure as finding more clusters. These two goals are in tension with each other since the most stable embedding is one that reduces to a single blob. Because HDBSCAN is a density-based clustering algorithm, additional favorable features of the UMAP output are well-separated and compact clusters. For the stability evaluation, we opt for a sample-based definition, where higher stability means that group assignments across different seeds are stable for each sample. The stability score is calculated through ``element-centric consistency'', a per-sample Jaccard variant of Ref. \cite{Gates2019}. We first define the cluster co-members for sample $i$ in embedding $r$ as $S^{(r)}_i = \left\{j \in \{1,\dots, n\} \setminus \{i\} : C_j^{(r)} = C_i^{(r)} \neq -1 \right\}$, where the group label $-1$ denotes a noise group. A large fraction of noise is therefore penalized. $n$ is the total number of samples. From this, we compute the Jaccard similarity for sample $i$ between embeddings $r$ and $t$:

\begin{align}
    J^{(r,t)}_i =
    \begin{cases}
        \dfrac{\left|S^{(r)}_i \cap S^{(t)}_i\right|}
        {\left|S^{(r)}_i \cup S^{(t)}_i\right|},
        & \text{if } S^{(r)}_i \cup S^{(t)}_i \neq \emptyset, \\[8pt]
        0,
        & \text{otherwise}
    \end{cases}
\end{align}
A higher Jaccard similarity indicates higher stability, because it means that over different embeddings $r$ and $t$ more samples get the same group assignment. We then average over all embeddings and samples, where $R$ denotes the number of embeddings, to obtain the mean element-centric consistency (ECC) as

\begin{align}
    \overline{\mathrm{ECC}} = \frac{1}{n} \sum_{i=1}^n \mathrm{ECC}_i \quad \text{with} \quad \mathrm{ECC}_i = \frac{2}{R(R-1)} \sum_{1 \le r < t \le R} J^{(r,t)}_i.
\end{align}
Because large clusters give high $J_i$ even for random assignments, we correct $\overline{\mathrm{ECC}}$ for chance by randomly permuting the labels while preserving the cluster size distribution. The adjusted ECC average follows as

\begin{align}
    \mathrm{ECC}\equiv \mathrm{ECC^{adjusted}}= \frac{\overline{\mathrm{ECC}} - \mathrm{\overline{\mathrm{ECC}}_{perm}}}{1 - \mathrm{\overline{\mathrm{ECC}}_{perm}}}.
\end{align}
We supplement this membership-based measure with the Davies--Bouldin index (DBI) and silhouette score to characterize cluster compactness and separation. The DBI is implemented in \texttt{scikit-learn} as follows \cite{scikit-learn}:
\begin{align}
    \mathrm{DBI} = \frac{1}{k} \sum_{i=1}^k \max_{j\neq i}R_{ij}, \quad  R_{ij} = \frac{c_i+c_j}{d_{ij}}
\end{align}
where $c_i$ denotes the average distance between all samples in cluster $i$ and its centroid. $d_{ij}$ is the distance between the cluster centroids $i$ and $j$. The DBI decreases (minimum 0) for more compact, better separated clusters.

The silhouette score evaluates the separation and density on a sample basis only, without any consideration of group centroids. It is defined as the average over all individual silhouette coefficients $s_i$:

\begin{align}
    \mathrm{SSC} = \frac{1}{N_\mathrm{samp}}\sum_{i = 1}^{N_\mathrm{samp}} s_i, \quad s_i = \frac{b_i-a_i}{\max(a_i,b_i)}.
\end{align}
Here, $a_i$ denotes the mean distance between sample $i$ and all other samples in the same cluster, while $b_i$ is the mean distance between sample $i$ and all samples in the nearest other cluster. Because the SSC and DBI rely on distances in the low-dimensional space and UMAP produces an inhomogeneous low-dimensional metric, we assign small weights in the objective function to these components.

We combine the different score components with weights and obtain the main score (MS) as

\begin{align} \label{eq:total_score}
    \mathrm{MS} = \mathrm{CCR} + \lambda_\mathrm{SSC} \mathrm{SSC} - \lambda_\mathrm{DBI} \mathrm{DBI} + \lambda_\mathrm{ECC} \mathrm{ECC} - \frac{\sigma_\mathrm{cluster}}{\mu_\mathrm{cluster}}.
\end{align}
$\sigma_\mathrm{cluster}$ is the standard deviation of the number of clusters identified across the embeddings and $\mathrm{CCR}$ denotes the regularization of the cluster count. We employ a two-step search for the optimal hyperparameters in which we vary the functional form of the CCR score only. The first search is to primarily provide a data-supported choice of the number of clusters in the data for a second, more focused hyperparameter search.

\subsection{Hyperparameters and Search Implementation}
\label{app:search_implementation}

We maximize Eq.~\ref{eq:total_score} using the tree-structured Parzen estimator implemented in \textsc{Optuna} \cite{optuna_2019,Bergstra2011TPE}. Each trial evaluates a proposed UMAP and HDBSCAN configuration and updates the proposal for subsequent trials. A short overview of the hyperparameters that we vary, their search ranges, and adopted values are listed in Table~\ref{tab:fiducial_hyperparameters}. For all optimization runs in both stages, we fix $\lambda_\mathrm{DBI}=\lambda_\mathrm{SSC}=0.05$ and perform 150 trials (optimization steps). Each configuration is evaluated using six data-sampling seeds and eight UMAP seeds, giving 48 realizations.

\begin{table}[t]\centering
\caption{Varied hyperparameters, search ranges, and adopted values
for the fiducial sample-based analysis.
\label{tab:fiducial_hyperparameters}}
\begin{ruledtabular}\begin{tabular}{llcc}
\multicolumn{1}{c}{Hyperparameter} & \multicolumn{1}{c}{Role} &
\multicolumn{1}{c}{Search range} & \multicolumn{1}{c}{Adopted value}
\\
\texttt{n\_neighbors} &
\parbox[c]{0.30\textwidth}{\raggedright\strut
Neighborhood size used by UMAP\strut} &
$\{15,\ldots,150\}$ & $36$ \\[4pt]
\texttt{min\_dist} &
\parbox[c]{0.30\textwidth}{\raggedright\strut
Controls how tightly samples can be packed in the embedding\strut} &
$[0,0.5]$ & $\simeq 2.35\times10^{-3}$ \\[4pt]
\texttt{local\_connectivity} &
\parbox[c]{0.30\textwidth}{\raggedright\strut
Number of neighbors assumed to be locally connected\strut} &
$[0.01,5]$ & $\simeq 2.57$ \\[4pt]
\texttt{repulsion\_strength} &
\parbox[c]{0.30\textwidth}{\raggedright\strut
Weight applied to negative samples\strut} &
$[0.1,5]$ & $4.55$ \\[4pt]
\texttt{negative\_sample\_rate} &
\parbox[c]{0.30\textwidth}{\raggedright\strut
Negative samples per positive sample during optimization\strut} &
$\{1,\ldots,35\}$ & $4$ \\[4pt]
\texttt{min\_cluster\_size} &
\parbox[c]{0.30\textwidth}{\raggedright\strut
Minimum number of samples in an HDBSCAN cluster\strut} &
$\{50,\ldots,600\}$ & $254$ \\[4pt]
\texttt{min\_samples} &
\parbox[c]{0.30\textwidth}{\raggedright\strut
Neighborhood threshold for HDBSCAN core points\strut} &
$\{15,\ldots,\texttt{min\_cluster\_size}\}$ & $232$ \\
\end{tabular}\end{ruledtabular}
\par\smallskip\noindent{\textit{Note.---} The first five hyperparameters belong to UMAP and the final
two to HDBSCAN. We use the Euclidean metric for UMAP and the
excess-of-mass cluster-selection method for HDBSCAN. Hyperparameters not
explicitly set retain their default values. The embedding dimensionality, \texttt{n\_components}, is set to 2.}
\end{table}

The first optimization run is aimed at finding a balance between maximizing the number of clusters and maintaining stable embeddings. We therefore use a linearly increasing CCR with the average number of found clusters as $\mathrm{CCR} = \mu_\mathrm{cluster}/{k}$, where $k$ is the reciprocal of the slope and $\mu_\mathrm{cluster}$ is the average number of clusters across the seeds. This search guides us toward a preferred number of clusters in the data. We can then use this information in a secondary run that is more strongly focused on that number of clusters. The free score parameters $k$ and the ECC weight $\lambda_\mathrm{ECC}$ span a space from greater stability (high $\lambda_\mathrm{ECC}$ and high $k$) to less stability in favor of finding more clusters (low $\lambda_\mathrm{ECC}$ and low $k$). For both score parameters, we test three distinct values, for a total of nine different combinations: $\lambda_\mathrm{ECC} \in \{1, 0.5, 0.25\}$ and $k \in \{5,7,10\}$. Across the nine optimization runs, we most commonly find eight or nine clusters. The exception is $\lambda_\mathrm{ECC} = 1$, $k=10$, where all 48 realizations collapse to two clusters.

For the second optimization stage, we change the CCR to a Gaussian, i.e., $\mathrm{CCR} = \exp\!\left[-(\mu_\mathrm{cluster} - k)^2/2\right]$, such that $k$ now becomes the target count. Based on the results of the first stage, additional optimizations are performed for the score parameters $k \in \{8,9\}$ and $\lambda_\mathrm{ECC} \in \{1, 0.25\}$. That means we are optimizing the hyperparameters to find, on average, either eight or nine clusters.

We choose the optimization run with $k=8$ and $\lambda_\mathrm{ECC} = 1$ as our fiducial result, based on a comparison of the unweighted score components. Most notably, this run obtains the highest raw stability score among all our second stage runs. Thus, we obtain 48 embeddings that together best fulfill the objective. The objective is designed to choose the hyperparameters for UMAP and HDBSCAN, but it does not yet tell us which of the 48 obtained embeddings to use for the subsequent analysis.

\subsection{Representative-Embedding Selection}
\label{subsec:choosingfiducial}

As outlined previously, we have 48 embeddings from which to choose our fiducial result. In each embedding, there are two large groups (corresponding to the High Mass and the Low Mass group). The Low Mass group commonly has one or two close satellite groups, mostly disconnected, but not always. The High Mass group sometimes splits apart into two groups -- as expected, this happens more often when there are more groups overall. There are always at least two small single- or double-event groups containing special events such as GW241011 or GW231123.

With the above in mind, we could simply choose a representative embedding by eye. However, we prefer a data-driven end-to-end analysis and with the components of the ECC score, outlined previously in Appendix~\ref{subsec:objective_score}, we can obtain an objective measurement of the most representative embedding. We recall the sample-based Jaccard similarity $J_i^{(r,t)}$ and averaging over all samples and embeddings, we write:

\begin{align}
    A_r = \frac{1}{R-1}\sum_{t\neq r}\frac{1}{n}\sum_{i=1}^{n}J_i^{(r,t)}
\end{align}
By choosing the embedding that maximizes $A_r$, we systematically select the embedding with the greatest similarity to all other 47 embeddings. We call this the most representative embedding of the data.

We noticed that many embeddings reach nearly the same high similarity score $A_r$. In addition, maximizing pairwise agreement can favor a partition that lies between two modes. For these reasons, we cross-check this choice with a consensus clustering: we build the co-association matrix $M_{ij}$ from all 48 embeddings, cut its average linkage tree into 8 clusters and rank all embeddings by their adjusted Rand index with the consensus partition. The linkage tree is a merge history tree where every sample starts as an individual cluster and is repeatedly merged into one large tree via the distance between two samples. The distance is computed as $1 - M_{ij}$. Our fiducial embedding (selected by $A_r$) ranks fourth against the consensus partition, indicating that it is a reasonable representative of the ensemble.

\section{Hierarchical Inference and Population Models}
\label{app:population_modeling}

We briefly outline the steps of hierarchical Bayesian inference, the standard analysis framework used in compact object population studies (see, e.g., \cite{Mandel2019HBI,HandbookOfGW2022}). We describe the binary black hole population in terms of source parameters $\theta = (m_1,q,z,\chieff)$, where $m_1$ is the primary mass in the source-frame, $q=m_2/m_1\leq1$ is the mass ratio, $z$ is the source redshift, and $\chieff$ is the effective inspiral spin. The population model is denoted by $p(\theta|\Lambda)$, where $\Lambda$ refers to the set of population model parameters.

\subsection{Hierarchical Likelihood}
The population likelihood is a product of all individual event likelihoods, $p(d_i|\theta)$, where $d_i$ is the GW strain data for event $i$. For a catalog containing $N_{\rm det}$ detected events and conditioning on the observed number
of detections, the population likelihood is
\begin{align}
    \mathcal{L}(\{d_i\}|\Lambda)
    &\propto \frac{1}{\xi(\Lambda)^{N_{\rm det}}} \prod_{i=1}^{N_{\rm det}} \int p(d_i|\theta)\, p(\theta|\Lambda)\,d\theta \nonumber\\
    &\propto \frac{1}{\xi(\Lambda)^{N_{\rm det}}} \prod_{i=1}^{N_{\rm det}} \frac{1}{N_i} \sum_{j=1}^{N_i} \frac{p(\theta_{ij}|\Lambda)}{\pi_i(\theta_{ij})}.
    \label{eq:hbi_likelihood}
\end{align}
The integral is approximated by importance sampling over the $N_i$ PE posterior samples $\{\theta_{ij}\}_{j=1}^{N_i}$ obtained by sampling under the PE prior $\pi_i(\theta)$. Selection effects, here referring to not detecting a fraction of GW events that occur in the Universe, are treated by introducing a population-level detection probability referred to as detection efficiency $\xi$. It is defined and estimated via Monte-Carlo importance sampling the simulated combined search injections of the O1--O4b observing runs \cite{O3InjectionsZenodo, InjectionsO4bZenodo, Essick2025InjectionCampaignO4} as
\begin{align} \label{eq:hbi_selection}
    \xi(\Lambda) = \int p_{\rm det}(\theta)\, p(\theta|\Lambda)\,d\theta
    \simeq \frac{1}{N_{\rm inj}} \sum_{k=1}^{N_{\rm found}} \frac{p(\theta_k|\Lambda)}{p_{\rm inj}(\theta_k)},
\end{align}
Here, $p_{\rm det}(\theta)$ is the detection probability of a GW event with source parameters $\theta$ given a detection criterion and a detector configuration. $p_{\rm inj}(\theta)$ is the injection sampling distribution, and $N_{\rm found}$ out of $N_{\rm inj}$ drawn injections pass the detection threshold in the injection campaigns.

We fit population models to different groups of BBH events. For the presented analysis framework to be self-consistent, the population likelihood and the selection correction must describe the same region of parameter space. We therefore use chirp-mass cuts, strongly resembling the UMAP-identified groups, to dissect the BBH population. We apply these chirp-mass cuts to both the event posterior samples and the injection samples before evaluating equations \eqref{eq:hbi_likelihood} and \eqref{eq:hbi_selection}. Events straddling two chirp-mass regions, i.e., those that have less than 80\% of samples in just one chirp-mass region, are excluded. We thus omit five events from this analysis, namely GW190408, GW191215, GW230624, GW230712 and GW240902, which lie between the intermediate chirp-mass region $\mathcal{R}_3$ and the high chirp-mass region $\mathcal{R}_4$. This follows the procedure of \cite{Amsellem2026UMAP} and prevents the selection normalization from being evaluated for a different population than the corresponding event likelihood.

\subsection{Population Models} \label{subsec:pop_models}

We factorize the baseline population distribution as $p(\theta|\Lambda) = p(m_1|\Lambda_m)\, p(q|m_1,\Lambda_m)\, p(z|\kappa)\, p(\chieff|q,\Lambda_\chi)$. The functional form used for $p(\chieff|q,\Lambda_\chi)$ differs between the baseline and correlation fits in the different stages described below. We first fit the complete GWTC-5.0 BBH catalog with a population model without an intrinsic $q$--$\chieff$ correlation. This fit is used to determine the primary mass and redshift population model parameters that are subsequently fixed for the individual chirp-mass group fits using a reduced model.

The primary mass is parameterized using a \textsc{Broken Power Law + 2 Peaks} model, exactly as found in the GWTC-5.0 population analysis \cite{GWTC5Population}. We also follow \cite{GWTC5Population} for the modeling of the secondary mass and the redshift distribution. The model parameters for both the primary and secondary masses are denoted by $\Lambda_m$ and we refer to \cite{GWTC5Population} for the individual components, smoothing terms, and normalization. The redshift distribution is parameterized by a power-law evolution of the source-frame merger-rate density, $p(z|\kappa) \propto \frac{dV_c}{dz} (1+z)^{\kappa-1}$, where $dV_c/dz$ is the differential comoving volume and the factor $(1+z)^{-1}$ converts source-frame time to detector-frame time.

Compared to \cite{GWTC5Population}, we model $\chieff$ instead of individual spin components. The $\chieff$ distribution is described as a $q$-independent truncated Gaussian on the interval $[-1,1]$, i.e.,

\begin{align} \label{eq:chieff_baseline}
    p(\chieff|\mu_{\chi,0},\sigma_{\chi,0}) = \mathcal{N}_{[-1,1]} \left( \chieff\middle| \mu_{\chi,0}, \sigma_{\chi,0} \right),
\end{align}
where $\mathcal{N}_{[a,b]}(x|\mu,\sigma)$ denotes a Gaussian with mean $\mu$ and standard deviation $\sigma$ (before the cut on the interval $[a,b]$), normalized over $a\leq x\leq b$. In the baseline model the distribution is independent of $q$. The baseline inference therefore varies the mass model parameters $\Lambda_m$, the redshift model parameter $\kappa$, and the effective-spin model parameters $(\mu_{\chi,0},\sigma_{\chi,0})$. We use the componentwise median mass and redshift model parameters from this fit as the fixed population background for the subsequent correlation analyses.

For the second-stage fits in the chirp-mass regions, we use the $q$--$\chieff$ correlation population model first presented in \cite{Callister2021qchieff} and analogous to the approach in \cite{Amsellem2026UMAP}. With the primary-mass, low-mass tapering and redshift model parameters fixed to the baseline global fit, the mass-ratio and effective inspiral spin distributions are refit. Additionally, we replace the stage-1 mass-ratio power-law with a Gaussian mass-ratio model with the same support as in stage-1. We thus write
\begin{align}
    p(q | m_1) = \frac{1}{Z(m_1)} \exp\left[-\frac{(q - q_0)^2}{2\sigma_{q_0}^2}\right] S(q m_1 \mid m_{2,\mathrm{low}}, \delta_{m_2}), \qquad \frac{m_{2,\mathrm{low}}}{m_1} \le q \le 1 ,
\end{align}
where $q_0$ and $\sigma_{q_0}$ define the location and width of the Gaussian mass-ratio distribution. $S(m_2 \mid m_{2,\mathrm{low}}, \delta_{m_2})$ denotes the low-mass tapering function, and $Z(m_1)$ normalizes $p(q|m_1)$ over $q \in [m_{2,\mathrm{low}}/m_1, 1]$ for every $m_1$. This is required to leave the primary-mass distribution unchanged.

The $\chieff$ distribution is again modeled as a Gaussian truncated to $[-1,1]$, but its mean, $\mu_{\chi,0}$, and width, $\sigma_{\chi,0}$, are now allowed to linearly vary with $q$,
\begin{align} \label{eq:chieff_model}
    p(\chieff|q,\Lambda_\chi) &= \mathcal{N}_{[-1,1]} \left[\chieff | \mu_\chi(q), \sigma_\chi(q) \right], \\
    \mu_\chi(q) &= \mu_{\chi,0} + \alpha_\chi(q-0.5), \\
    \log_{10}\sigma_\chi(q) &= \log_{10}\sigma_{\chi,0} + \beta_\chi(q-0.5).
\end{align}

The parameters $\mu_{\chi,0}$ and $\sigma_{\chi,0}$ are defined at $q=0.5$ and $\alpha_\chi$ and $\beta_\chi$ describe how the mean and width evolve with the mass ratio.

We first apply this correlation model to the complete GWTC-5.0 BBH catalog. We then repeat the analysis independently in each chirp-mass region while retaining the same fixed mass and redshift model parameters. Because one of the chirp-mass regions (corresponding to the Extreme Low Mass group) only contains four events, we do not attempt to fit the full correlation model. Instead, we only fit the mean and width of $q$ and $\chieff$, while fixing $\alpha_\chi = \beta_\chi = 0$. Table \ref{tab:twostage_params} lists the population parameters and their priors and indicates which parameters vary at each stage.

\begin{table*}[h]
\caption{\label{tab:twostage_params}Population model parameters, priors and inference status for the two-stage analysis (see Appendix \ref{subsec:pop_models}). ``Fixed'' refers to parameters that are not varied in the fit and fixed to their componentwise median values from the stage-1 fit. Regions with a single event are not fitted and the ``reduced'' fit is used for chirp-mass regions with fewer than 7 events. ``--'' marks a parameter that is not part of that stage's model.}
\footnotesize
    \begin{tabular}{llllll}
        \hline\hline
        Parameter & Description & Prior & Stage 1 & Stage 2 (full) & Stage 2 (reduced) \\ \hline
        $\alpha_1$ & Power-law index of 1st primary-mass power law & $\mathcal{U}(-4,12)$ & free & fixed & fixed \\
        $\alpha_2$ & Power-law index of 2nd primary-mass power law & $\mathcal{U}(-4,12)$ & free & fixed & fixed \\
        $m_{\mathrm{break}}$ & Power-law break location [$\msun$] & $\mathcal{U}(20,50)$ & free & fixed & fixed \\
        $\mu_1$ & Location of the first peak [$\msun$] & $\mathcal{U}(5,20)$ & free & fixed & fixed \\
        $\sigma_1$ & Width of the first peak [$\msun$] & $\mathcal{U}(0,10)$ & free & fixed & fixed \\
        $\mu_2$ & Location of the second peak [$\msun$] & $\mathcal{U}(25,60)$ & free & fixed & fixed \\
        $\sigma_2$ & Width of the second peak [$\msun$] & $\mathcal{U}(0,10)$ & free & fixed & fixed \\
        $m_{\mathrm{1,low}}$ & Lower edge of taper function [$\msun$] & $\mathcal{U}(3,10)$ & free & fixed & fixed \\
        $\delta_{\mathrm{m,1}}$ & Mass range of low-mass tapering [$\msun$] & $\mathcal{U}(0,10)$ & free & fixed & fixed \\
        $\lambda_0,\lambda_1$ & Mixing fractions between power law and peaks & $\mathrm{Dir}(\alpha=(1,1,1))$ & free & fixed & fixed \\
        $m_{\mathrm{high}}$ & Maximum mass for distribution [$\msun$] & $\delta(m_{\mathrm{high}}-300)$ & fixed & fixed & fixed \\ \hline
        $m_{\mathrm{2,low}}$ & Lower edge of taper function in $m_2$ [$\msun$] & $\mathcal{U}(3,m_{\mathrm{1,low}})$ & free & fixed & fixed \\
        $\delta_{\mathrm{m,2}}$ & Mass range of low-mass tapering in $m_2$ [$\msun$] & $\mathcal{U}(0,10)$ & free & fixed & fixed \\
        $\beta_q$ & Power-law index of mass-ratio power law & $\mathcal{U}(-2,7)$ & free & -- & -- \\
        $q_0$ & Location of the Gaussian in $q$ & $\mathcal{U}(0,1)$ & -- & free & free \\
        $\sigma_{q_0}$ & Width of the Gaussian in $q$ & $\mathcal{U}(0.05,1)$ & -- & free & free \\ \hline
        $\mu_{\chi,0}$ & Location of the $\chi_{\mathrm{eff}}$ Gaussian (at $q=0.5$ in Stage~2) & $\mathcal{U}(-1,1)$ & free & free & free \\
        $\log_{10}\sigma_{\chi,0}$ & Width of the $\chi_{\mathrm{eff}}$ Gaussian (at $q=0.5$ in Stage~2) & $\mathcal{U}(-2,0.5)$ & free & free & free \\
        $\alpha_\chi$ & Slope of $\mu_\chi(q)$ & $\mathcal{U}(-2.5,2.5)$ & -- & free & $0$ \\
        $\beta_\chi$ & Slope of $\log_{10}\sigma_\chi(q)$ & $\mathcal{U}(-4,4)$ & -- & free & $0$ \\ \hline
        $\kappa$ & Power-law index on comoving merger rate evolution & $\mathcal{U}(-6,6)$ & free & fixed & fixed \\ \hline
        \multicolumn{3}{l}{Number of free parameters} & 17 & 6 & 4 \\
        \hline\hline
    \end{tabular}
\end{table*}

\clearpage\twocolumngrid\bibliography{sample701}

\end{document}